\documentclass[aps,prd,10pt,twocolumn,superscriptaddress,floatfix,nofootinbib,longbibliography]{revtex4-2}

\usepackage{graphicx}
\usepackage{dcolumn}
\usepackage{bm}
\usepackage{amsmath,amssymb}
\usepackage{multirow}
\usepackage{array}
\usepackage{longtable}
\usepackage[table]{xcolor}
\usepackage[normalem]{ulem}
\usepackage[colorlinks,urlcolor=blue,citecolor=blue,linkcolor=blue]{hyperref}

\begin{document}

\title{Empirical mass--spin structure of individual merging black holes in GWTC-5.0}

\author{Yi Gong}
\affiliation{School of Electrical and Electronic Engineering, Wuhan Polytechnic University, Wuhan 430023, China}
\author{Zhoujian Cao} 
\email[Zhoujian Cao:~]{zjcao@bnu.edu.cn}
\affiliation{School of Physics and Astronomy, Beijing Normal University, Beijing 100875, China}
\affiliation{School of Fundamental Physics and Mathematical Sciences, Hangzhou Institute for Advanced Study, University of Chinese Academy of Sciences, 
Hangzhou 310024, China}

\date{\today}

\begin{abstract}
The masses and spins of merging black holes (BHs) encode their formation histories across isolated binary evolution and dynamical assembly.
With hundreds of detections now available, empirical clustering offers a direct view of the observed data alongside hierarchical population modeling.
We analyze $554$ individual BHs above $3\,M_{\odot}$ across $281$ events in the cumulative Gravitational-Wave Transient Catalog (GWTC-5.0).
We fit full-covariance Gaussian mixtures to posterior medians in log mass $\log_{10}M$, aligned spin $a_{z}$, and in-plane spin magnitude $a_{\perp}$.
Event-grouped cross-validation selects $K=4$ components, yet the three-dimensional density is bimodal.
It peaks at $9.2$ and $32.1\,M_{\odot}$, with a deep valley at $14.5\,M_{\odot}$.
$75\%$ of BHs in the low-mass component and $92\%$ of those in the three massive components stay on their side of $14.5\,M_{\odot}$ in at least $90\%$ of $200$ joint posterior-draw catalogs.
These catalogs also confirm $12$ cross-valley binaries pairing a massive primary with a low-mass companion.
Above $14.5\,M_{\odot}$, three overlapping components divide a single massive peak with no valley between them.
They consist of a massive core holding $55\%$ of all BHs, a narrow near-zero-$a_{z}$ wing, and a broad-spin component.
Refitting the mixture to a subset of $100$ posterior-draw catalogs breaks this spin split, dropping mean massive-component Jaccard overlaps to $0.12$--$0.41$.
This breakdown is consistent with individual spin posteriors that typically remain wider than the spacing between component centers.
Pairing individual labels into binaries yields $68$ massive cross-component systems.
In $67$ of them, the heavier primary lies outside the massive core while the lighter companion stays inside it.
This asymmetry is consistent with narrower primary $a_{z}$ posteriors under the mass-weighted effective spin $\chi_{\rm eff}$ and the higher mass scale of the broad-spin component.
These results separate data-supported mass bimodality in GWTC-5.0 from massive-BH spin groupings and pairing asymmetries shaped by spin priors and measurement precision.
\end{abstract}
\maketitle

\section{Introduction}
\label{sec:intro}

The astrophysical origin of binary black holes (BBHs) remains a central open question in gravitational-wave astronomy~\cite{Mandel:2018hfr,Gerosa:2021mno}.
Different formation channels leave distinct signatures in the masses, spins, and pairing of merging black holes (BHs).
Isolated binary evolution through common-envelope phases or stable mass transfer favors spins aligned with the orbit~\cite{Mandel:2018hfr}.
With efficient angular-momentum transport, these spins are often modest unless tidal spin-up acts in tight binaries~\cite{Fuller:2019sxi,Olejak:2024qxr}.
Chemically homogeneous evolution also favors aligned spins~\cite{Mandel:2015qlu}, mostly in massive, near-equal-mass binaries~\cite{Marchant:2016wow,deMink:2016vkw}.
By contrast, dynamical assembly in dense globular or nuclear star clusters yields largely isotropic spins~\cite{Mandel:2018hfr,Rodriguez:2019huv} and favors heavy-BH pairing through mass segregation~\cite{Mandel:2018hfr,Baibhav:2020xdf}.
In active galactic nucleus (AGN) disks, gas torques can instead align spins~\cite{Stone:2016wzz} and trap migrating BHs~\cite{Bellovary:2015ifg,AGNTrap:2026}.
Across dynamical environments, hierarchical mergers of earlier remnants populate masses above stellar pair-instability limits~\cite{Rodriguez:2019huv,Baibhav:2020xdf}.
Remnants of comparable-mass mergers often have characteristic spin magnitudes near $|a|\simeq 0.7$~\cite{Buonanno:2007sv,Hofmann:2016yih,Fishbach:2017dwv,Gerosa:2021mno,SpinPlateau:2021}.

LIGO--Virgo--KAGRA (LVK) observations across cumulative Gravitational-Wave Transient Catalog (GWTC) releases through GWTC-5.0 now span hundreds of merger candidates~\cite{LIGOScientific:2026wfs}.
Hierarchical Bayesian analyses using full parameter-estimation (PE) posteriors and selection corrections~\cite{Mandel:2018mve} frequently recover a structured mass distribution~\cite{Tiwari:2020otp,SmokingGun:2026,Guttman:2026}.
Reported features include a primary-mass peak near $10\,M_{\odot}$~\cite{Edelman:2021zkw,LIGOScientific:2025pvj,LIGOScientific:2026ctl}, a localized depletion near $14\,M_{\odot}$ ~\cite{Guttman:2026}, an excess at $30$--$35\,M_{\odot}$~\cite{MidThirties:2025,Guttman:2026}, and a high-mass tail~\cite{LIGOScientific:2025pvj,Guttman:2026}.
Many studies also report mass-dependent spin trends, from narrow, mildly positive effective spins at low mass to broader effective-spin distributions at high mass~\cite{Antonini:2024het,Plunkett:2026pxt,Flanagan:2026btu,SpinStruct:2026}.
Yet recent GWTC-4.0 and GWTC-5.0 studies still differ on the number of BBH subpopulations~\cite{Banagiri:2025,Ray:2026uur,RJMCMCSub:2026,Guttman:2026,ThreeSpinPop:2026} and on massive-BH spin orientations depending on model assumptions~\cite{AGNHier:2026,ModelAgnostic4D:2026,Wolfe:2026meb}.
A key physical reason is that gravitational-wave inspirals constrain the mass-weighted effective spin $\chi_{\rm eff}$ much better than individual component spins~\cite{Purrer:2015nkh,Ng:2018gqa}.
Single-event posteriors for spin magnitudes and tilts therefore often remain wide and sensitive to the adopted PE spin prior~\cite{SpinReview:2026,SpinPriorVolume:2026}.
Recent work confirms that prior geometry and model degeneracies can shift inferred spin magnitudes or produce apparent tilt features~\cite{SpinPriorVolume:2026,PriorDegTilt:2026}.

Alongside model-dependent hierarchical inference, direct empirical methods offer a complementary view of the detected catalog.
Nonparametric density estimation~\cite{Sadiq:2022mwm}, manifold clustering~\cite{UMAPBH:2026}, and Gaussian mixture model (GMM) clustering~\cite{GMMClust:2019} examine catalog structure before imposing astrophysical population models.
Many population and clustering studies, however, operate in ordered binary coordinates~\cite{LIGOScientific:2025pvj,LIGOScientific:2026ctl,GMMClust:2019,UMAPBH:2026}.
That representation can mix single-BH properties with binary pairing~\cite{Fishbach:2019bbm}. The mock-catalog GMM study included neutron-star--BH binaries as a separate class~\cite{GMMClust:2019}.
Working at the individual-BH level unifies the selected BHs into one empirical map and separates single-object structure from binary pairing.
Combining this empirical map with joint PE posterior draws and single-object resolution tests then addresses a sharper question.
It distinguishes catalog structures genuinely resolved by current data from patterns shaped by spin priors and finite measurement precision.

Here we analyze $554$ individual BHs above $3\,M_{\odot}$ across $281$ GWTC-5.0 events.
We describe each BH in Cartesian coordinates $(\log_{10}M,a_{z},a_{\perp})$, separating log mass, aligned spin, and in-plane spin magnitude on orthogonal axes.
We fit full-covariance GMMs to catalog medians with event-grouped cross-validation (CV), then test the components with joint posterior draws, spin-resolution checks, and binary pairing.
Three main findings emerge.
First, CV selects $K=4$ components in median space, yet the three-dimensional density is bimodal across a deep valley at $14.5\,M_{\odot}$.
Applying this fixed boundary to joint posterior draws identifies $12$ cross-valley binaries.
Second, above $14.5\,M_{\odot}$, three overlapping components divide a single massive peak into a massive core, a near-zero-$a_{z}$ wing, and a broad-spin component.
Refitting on posterior-draw catalogs breaks this spin grouping as expected when typical spin posteriors remain wider than the spacing between component centers.
Resolving massive spin classes object by object therefore requires tighter single-event precision rather than larger catalogs alone.
Third, combining individual labels into binaries reveals a strong asymmetry among the $68$ massive cross-component pairs.
In $67$ of them, the heavier primary lies outside the massive core while the lighter companion stays inside it.
This pattern may reflect narrower primary spin posteriors under $\chi_{\rm eff}$ and the higher mass scale of the broad-spin component, rather than requiring a pairing law.

The remainder of this paper is organized as follows.
Section~\ref{sec:method} defines the GWTC-5.0 BH sample, Cartesian spin coordinates, and event-grouped model-selection method.
Section~\ref{sec:result} presents the bimodal mass density, the four components, posterior-draw stability, single-BH spin resolution, and binary pairing.
Section~\ref{sec:discussion} interprets these results astrophysically, compares them with hierarchical population studies, and outlines the role of empirical clustering.
Section~\ref{sec:conclusion} summarizes our work.
Appendix~\ref{app:membership} lists the reference $K=4$ GMM responsibilities $P_{ik}$ for all $554$ catalog BHs in Table~\ref{tab:app-membership}.
\section{Data and empirical classification}
\label{sec:method}

\subsection{Black hole sample and Cartesian spin coordinates}
\label{subsec:data}

We draw our sample from the cumulative GWTC-5.0 release~\cite{LIGOScientific:2026wfs}, which lists $390$ candidates with astrophysical probability $p_{\rm astro}\ge 0.5$ building on GWTC-1 through GWTC-4.0~\cite{LIGOScientific:2018mvr,LIGOScientific:2020ibl,LIGOScientific:2021usb,KAGRA:2021vkt,LIGOScientific:2025slb}.
We compile $282$ high-significance events with public PE posteriors.
Because source classifications remain uncertain near the neutron-star--BH boundary, as illustrated by the secondary of GW190814\_211039~\cite{LIGOScientific:2020zkf,LIGOScientific:2021usb}, we retain every compact object with posterior median source-frame mass $M>3\,M_{\odot}$.
Excluding one event with both components below $3\,M_{\odot}$, the resulting sample contains $N=554$ individual BHs from $281$ events, consisting of $273$ BBH pairs and the BH member from $8$ neutron-star--BH or mass-gap systems.
We analyze the unweighted detected catalog to characterize the empirical structure present in the released data before introducing population or sensitivity models.

For each posterior sample of BH $i$, let $(a_x,a_y,a_z)$ denote its dimensionless spin vector with the $z$-axis along the orbital angular momentum.
Gravitational-wave inspiral phasing constrains $a_{z}$ through the mass-weighted effective spin $\chi_{\rm eff}=(m_1 a_{1z}+m_2 a_{2z})/(m_1+m_2)$~\cite{Ajith:2009bn,Ng:2018gqa}, where $m_1\ge m_2$ are the primary and secondary component masses and $a_{1z},a_{2z}$ are their aligned spins.
By contrast, the in-plane precessing components $(a_x,a_y)$ remain generally weakly constrained~\cite{Purrer:2015nkh,SpinReview:2026}.
To display $a_{z}$ and the in-plane spin magnitude on orthogonal axes, we omit the instantaneous azimuthal phase and parameterize each spin by
\begin{align}
a_{z} &= |a|\cos\theta\,, \label{eq:az}\\
a_{\perp} &= \sqrt{a_x^2+a_y^2} = |a|\sqrt{1-\cos^2\theta}\,, \label{eq:ap}
\end{align}
where $|a|$ is the spin magnitude and $\theta$ is the tilt angle from the orbital angular momentum.
These orthogonal spin projections form a flat half-plane with $a_{\perp}\ge 0$, which we refer to as Cartesian spin coordinates in contrast to polar $(|a|,\cos\theta)$ coordinates.
For clustering, each BH is represented by its exact marginal posterior medians $\mathbf{x}_i=(\log_{10}M_i,a_{z,i},a_{\perp,i})$, with $M_i$ in $M_{\odot}$.

\subsection{Mixture model and event-grouped selection}
\label{subsec:diagnostics}
Across the $554$ catalog BHs, $M$ spans $3.7$--$135.6\,M_{\odot}$, $a_{z}$ spans $-0.44$ to $+0.80$ with median $+0.03$, and $a_{\perp}$ spans $0.02$ to $0.71$ with median $0.34$.
The catalog median posterior standard deviations are $\sigma_{\log_{10}M}^{\rm post}=0.073$, $\sigma_{a_{z}}^{\rm post}=0.260$, and $\sigma_{a_{\perp}}^{\rm post}=0.257$.

Before fitting, we standardize each feature $f\in\{\log_{10}M,a_{z},a_{\perp}\}$ to zero mean and unit variance, $\widetilde{x}_{i,f}=(x_{i,f}-\bar{x}_f)/s_f$.
We model the standardized density as a $K$-component full-covariance GMM,
\begin{equation}
p(\widetilde{\mathbf{x}})=\sum_{k=1}^{K}\pi_k\,
\mathcal{N}\!\left(\widetilde{\mathbf{x}}\mid
\widetilde{\boldsymbol{\mu}}_k,\widetilde{\boldsymbol{\Sigma}}_k\right),
\qquad \sum_{k=1}^{K}\pi_k=1\,,
\label{eq:gmm}
\end{equation}
where $\pi_k$ are mixing weights, $\widetilde{\boldsymbol{\mu}}_k$ are means, and $\widetilde{\boldsymbol{\Sigma}}_k$ are $3\times 3$ covariance matrices.
This model has $N_{\rm par}=10K-1$ free parameters.
We fit Eq.~\eqref{eq:gmm} across $K=1$--$20$ using multi-start expectation maximization (EM)~\cite{Dempster:1977em,bishop2006pattern}.\footnote{GMMs are fitted with \texttt{scikit-learn}~\cite{Pedregosa:2011ork}; each CV fold uses 20 initializations, with initial means randomly selected from the training data.}
In each converged fit, BH $i$ has posterior responsibility $P_{ik}=\pi_k\mathcal{N}(\widetilde{\mathbf{x}}_i\mid\widetilde{\boldsymbol{\mu}}_k,\widetilde{\boldsymbol{\Sigma}}_k)/\sum_j\pi_j\mathcal{N}(\widetilde{\mathbf{x}}_i\mid\widetilde{\boldsymbol{\mu}}_j,\widetilde{\boldsymbol{\Sigma}}_j)$ for component $k$.
We assign each BH to its highest-responsibility component while retaining the full probability vector.
Components are ordered by increasing responsibility-weighted mean mass $\sum_i P_{ik}M_i/\sum_i P_{ik}$.
We transform all fitted Gaussian means and standard deviations back to physical units for reporting.

To choose the component count $K$ by out-of-sample predictive density, we run ten-fold event-grouped CV over five random partitions of the $281$ events.
Both BHs of every binary stay in the same fold to prevent within-event leakage.
Within each fold, we compute the standardization mean $\bar{\mathbf{x}}_{\rm tr}$ and standard deviation $\mathbf{s}_{\rm tr}$ from the nine training folds.
We then evaluate each held-out BH in standardized coordinates and convert its log-density back to physical coordinates $(\log_{10}M,a_{z},a_{\perp})$ by subtracting the scaling log-Jacobian,
\begin{equation}
\langle\ln\mathcal{L}\rangle_{\rm CV}(K)=\frac{1}{5N}\sum_{r=1}^{5}\sum_{i=1}^{N}
\left[\widetilde{\ell}_i^{(r)}(K)-\sum_{f}\ln s_{{\rm tr},f}^{(r,t(i))}\right],
\label{eq:cvscore}
\end{equation}
where $\widetilde{\ell}_i^{(r)}(K)$ is the held-out standardized log-density of BH $i$ in partition $r$, and $t(i)$ labels its test fold.
Let $\widehat{K}$ denote the component count that maximizes $\langle\ln\mathcal{L}\rangle_{\rm CV}(K)$.
We compare each candidate $K$ against $\widehat{K}$ on the same BHs to form the paired mean difference $\Delta\langle\ln\mathcal{L}\rangle_{\rm CV}(K;\widehat{K})$.
Its standard error $\sigma_{\rm cl}(K;\widehat{K})$ is estimated from $2000$ event-clustered bootstrap resamples of the $281$ events without refitting the mixtures.
Under a paired-difference variant of the modified one-standard-error rule~\cite{Yates:2021mse,Yates:2023cv}, a model qualifies if
\begin{equation}
\Delta\langle\ln\mathcal{L}\rangle_{\rm CV}(K;\widehat{K})\;\ge\;-\sigma_{\rm cl}(K;\widehat{K})\,,
\label{eq:rule}
\end{equation}
and we adopt the smallest qualifying $K$ as $K_{\rm ref}$.

\section{Empirical mass--spin structure and stability}
\label{sec:result}

\subsection{Bimodal mass density and four-component decomposition}
\label{subsec:k4}

\begin{figure}[tbp]
    \centering
    \includegraphics[width=\columnwidth]{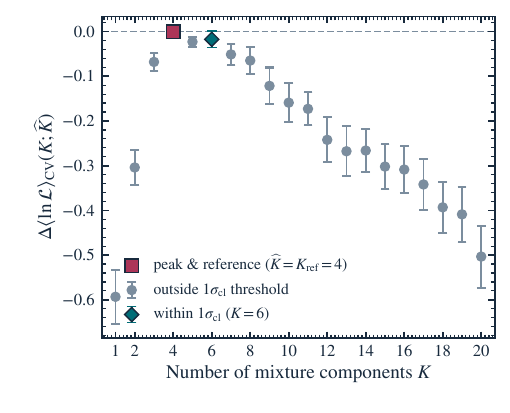}
    \caption{Event-grouped CV score differences $\Delta\langle\ln\mathcal{L}\rangle_{\rm CV}(K;\widehat{K})$ relative to $\widehat{K}=4$ across $K=1$--$20$ in $(\log_{10}M,a_{z},a_{\perp})$, with event-clustered bootstrap standard errors $\sigma_{\rm cl}(K;\widehat{K})$.
    The dashed line marks zero difference, and the filled square marks the unique peak and reference choice $\widehat{K}=K_{\rm ref}=4$.
    The diamond marks the only other qualifying model at $K=6$ with $-0.94\,\sigma_{\rm cl}$, while gray circles lie outside the $1\sigma_{\rm cl}$ threshold.}
    \label{fig:model}
\end{figure}

\begin{figure}[tbp]
    \centering
    \includegraphics[width=\columnwidth]{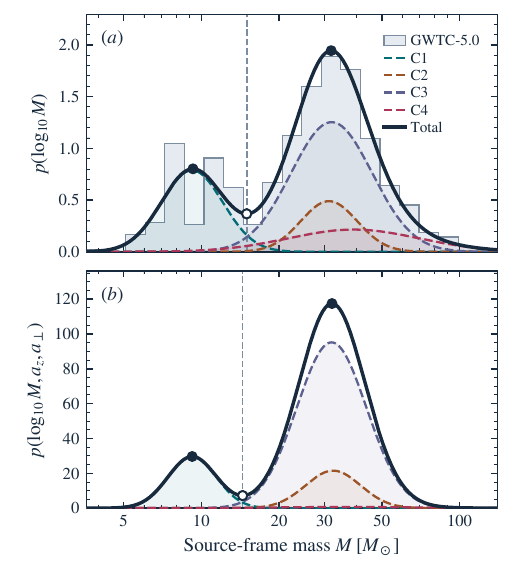}
    \caption{Bimodal density structure of the reference $K=4$ Cartesian GMM.
    Panel (a) compares the histogram of all $554$ catalog BHs against the one-dimensional marginal density in $\log_{10}M$ and its four weighted components.
    Filled circles mark the marginal peaks at $9.3$ and $31.8\,M_{\odot}$, while the open circle and dashed vertical line mark the valley at $15.0\,M_{\odot}$, where the density drops by a factor of $2.2$ relative to the lower peak.
    Panel (b) shows the three-dimensional density $p(\log_{10}M,a_{z},a_{\perp})$ along the straight line connecting its two local maxima at $9.2$ and $32.1\,M_{\odot}$.
    Along this segment, the density drops by a factor of $4.1$ relative to the lower peak and reaches a minimum at $14.5\,M_{\odot}$, marked by the open circle and dashed vertical line.}
    \label{fig:density}
\end{figure}

\begin{figure*}[tbp]
    \centering
    \includegraphics[width=\textwidth]{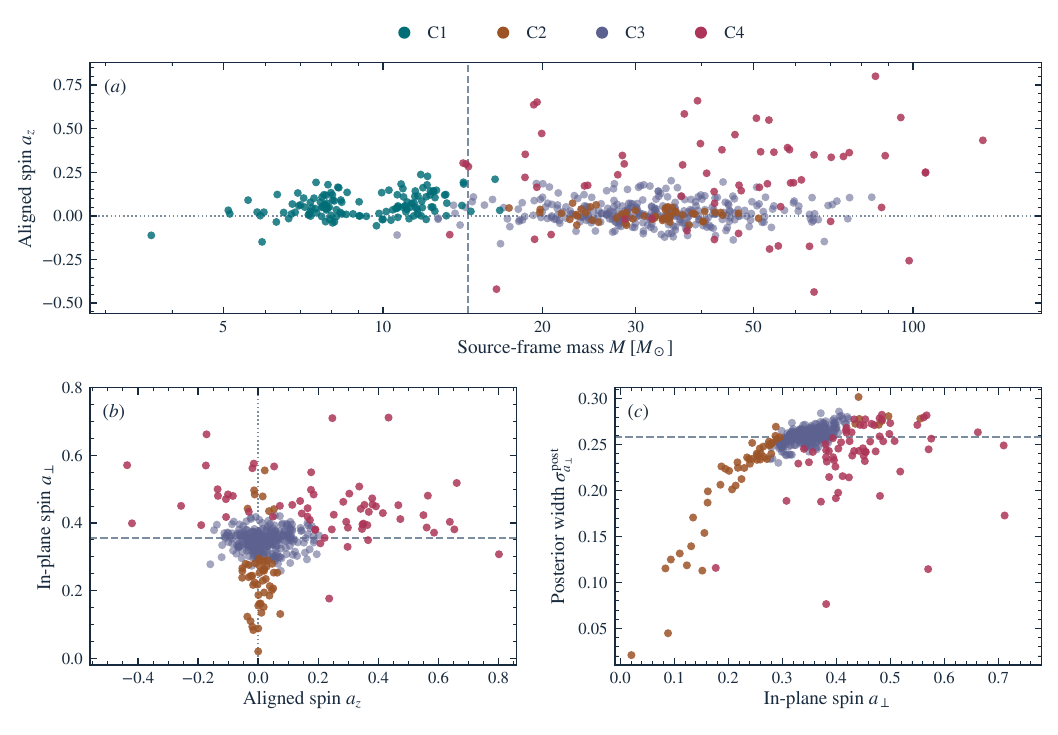}
    \caption{Mass and spin structure of the $K=4$ Cartesian GMM decomposition.
    Panel (a) shows all $554$ catalog BHs in source-frame mass $M$ and posterior median aligned spin $a_{z}$.
    The vertical dashed line marks the $14.5\,M_{\odot}$ density minimum, and the dotted line marks $a_{z}=0$.
    Panels (b) and (c) show the $423$ BHs in C2--C4.
    Panel (b) displays the posterior median spin plane $(a_{z},a_{\perp})$, where the dashed horizontal line marks the unconditional reference-prior median at $a_{\perp}\simeq 0.356$ and the dotted line marks $a_{z}=0$.
    Panel (c) plots the per-BH posterior standard deviation $\sigma_{a_{\perp}}^{\rm post}$ against posterior median $a_{\perp}$, with the dashed line marking the reference-prior width of $0.258$.}
    \label{fig:k4}
\end{figure*}

\begin{table*}[tbp]
\footnotesize
\caption{Summary of components C1--C4 in the $K=4$ Cartesian GMM, ordered by increasing responsibility-weighted mean mass.
We report each component's mixing weight $\pi_k$, assigned BH count $n$, and fitted Gaussian parameters $\mu\pm\sigma$ in physical units.
The last two columns give the assigned-member median mass with its 5th to 95th percentile range and the median single-BH posterior spin widths.}
\label{tab:k4}
\begin{ruledtabular}
\begin{tabular}{cccccccc}
 & & &
\multicolumn{3}{c}{Fitted Gaussian ($\mu\pm\sigma$)} &
\multicolumn{1}{c}{Member $M$ [$M_{\odot}$]} &
\multicolumn{1}{c}{Median PE width} \\
\cline{4-6} \cline{7-7} \cline{8-8}
$k$ & $\pi_k$ & $n$ &
$\log_{10}M$ & $a_{z}$ & $a_{\perp}$ &
med.\ [$90\%$] & $(\sigma_{a_{z}}^{\rm post},\,\sigma_{a_{\perp}}^{\rm post})$ \\
\hline
1 & 0.235 & 131 & $0.964\pm 0.119$ & $+0.062\pm 0.067$ & $0.278\pm 0.072$ & $9.0\,[5.9,13.2]$ & $(0.220,\,0.244)$ \\
2 & 0.134 & 52 & $1.494\pm 0.109$ & $+0.005\pm 0.030$ & $0.279\pm 0.102$ & $32.6\,[20.9,43.6]$ & $(0.195,\,0.234)$ \\
3 & 0.494 & 307 & $1.505\pm 0.157$ & $+0.021\pm 0.068$ & $0.347\pm 0.031$ & $32.1\,[18.0,60.5]$ & $(0.276,\,0.260)$ \\
4 & 0.137 & 64 & $1.590\pm 0.253$ & $+0.184\pm 0.251$ & $0.432\pm 0.090$ & $46.5\,[14.8,97.9]$ & $(0.276,\,0.245)$ \\
\end{tabular}
\end{ruledtabular}
\end{table*}

Figure~\ref{fig:model} displays the paired event-grouped CV score differences across $K=1$--$20$ from Eq.~\eqref{eq:cvscore}.
The score peaks uniquely at $\widehat{K}=4$, reaching $\langle\ln\mathcal{L}\rangle_{\rm CV}=+2.248$.
All simpler models with $K\le 3$ lie well below the one-standard-error threshold.
Above $\widehat{K}=4$, the $K=5$ model also falls outside this threshold, and only $K=6$ qualifies.
Under Eq.~\eqref{eq:rule}, we adopt $K_{\rm ref}=\widehat{K}=4$ as our reference median-space decomposition.
At $K=4$, the highest-likelihood fits from $200$ $k$-means initializations and from $500$ random data-point initializations yield the same solution with identical component assignments.

Although CV selects four Gaussian components, the fitted mixture density from Eq.~\eqref{eq:gmm} contains only two peaks rather than four.
As shown in Fig.~\ref{fig:density}(a), the one-dimensional marginal density in $\log_{10}M$ peaks at $9.3$ and $31.8\,M_{\odot}$ with a valley at $15.0\,M_{\odot}$.
Components C2, C3, and C4 overlap beneath the massive peak without separate modes.
Direct mode finding on the full three-dimensional density in $(\log_{10}M,a_{z},a_{\perp})$ likewise reveals only two local maxima at $9.2$ and $32.1\,M_{\odot}$.
Along their connecting segment in Fig.~\ref{fig:density}(b), the density falls to a deep minimum at $14.5\,M_{\odot}$.
Above $14.5\,M_{\odot}$, no intervening valley separates C2, C3, and C4.
Figure~\ref{fig:k4} and Table~\ref{tab:k4} show the resulting four components across mass and spin space.
Below we describe each component using assigned-member medians and central $90\%$ intervals from the 5th to 95th percentiles.

\textbf{Low-mass group C1.}
In Fig.~\ref{fig:k4}(a), component C1 isolates the low-mass peak below $14.5\,M_{\odot}$, containing $131$ BHs or $24\%$ of the catalog.
Its members cluster near a median mass of $9.0\,M_{\odot}$, with $95\%$ below $13.2\,M_{\odot}$ and zero objects above $17\,M_{\odot}$.
Aligned spins are mildly positive around $a_{z}\simeq +0.051$, spanning $-0.03$ to $+0.18$ with very few strongly anti-aligned members.
In-plane spins sit near $a_{\perp}\simeq 0.295$, spanning $0.17$ to $0.38$, corresponding to marginal $|a|\simeq 0.39$ and $\cos\theta\simeq +0.23$.
Component C1 also absorbs five of the eight single-BH systems.

\textbf{Massive core C3.}
Component C3 is the largest component, containing $307$ BHs, or $55\%$ of the catalog, with median mass $32.1\,M_{\odot}$.
Aligned spins sit near $a_{z}\simeq +0.011$, spanning $-0.09$ to $+0.14$.
In-plane spins pack tightly around $a_{\perp}\simeq 0.350$, spanning $0.30$ to $0.40$, corresponding to marginal $|a|\simeq 0.46$ and $\cos\theta\simeq +0.06$.
This narrow core lies near the marginal medians of our reference spin prior~\cite{LIGOScientific:2026wfs,LIGOScientific:2018mvr}, which assumes uniform $|a|\sim U[0,0.99]$ and isotropic orientation.
On the half-disk $a_{\perp}\ge 0$ and $a_{z}^2+a_{\perp}^2\le 0.99^2$, this prior has the non-uniform density $p(a_{z},a_{\perp})\propto a_{\perp}/(a_{z}^2+a_{\perp}^2)$~\cite{Callister:2021gxf}.
Its unconditional medians are $0.000$ in $a_{z}$ and $0.356$ in $a_{\perp}$, with standard deviations $0.330$ and $0.258$, shown as dashed lines in Fig.~\ref{fig:k4}(b) and Fig.~\ref{fig:k4}(c).
Across the full catalog, the data narrow the median posterior width from $0.330$ to $0.260$ in $a_{z}$ but leave it at $0.257$ in $a_{\perp}$.
All $307$ C3 members retain such prior-scale widths with $\sigma_{a_{\perp}}^{\rm post}\ge 0.230$, and their median width of $0.260$ matches the prior value of $0.258$.
Component C3 is therefore consistent with prior compression rather than an intrinsic physical cluster near $|a|\simeq 0.46$.

\textbf{Near-zero-$a_{z}$ wing C2.}
Component C2 contains $52$ BHs at the same mass scale as C3, with median mass $32.6\,M_{\odot}$.
All $52$ members satisfy $|a_{z}|\le 0.1$, with median $a_{z}=+0.004$ spanning $-0.05$ to $+0.05$.
In-plane spins sit near $a_{\perp}\simeq 0.244$, spanning $0.09$ to $0.48$, corresponding to marginal $|a|\simeq 0.31$ and $\cos\theta\simeq +0.04$.
In Fig.~\ref{fig:k4}(b), C2 is narrow in $a_{z}$ with fitted width $\sigma_{a_{z}}=0.030$ but wide in $a_{\perp}$ with $\sigma_{a_{\perp}}=0.102$, compared with $0.031$ for C3.
Its members also have tighter aligned-spin constraints than C3, with median $\sigma_{a_{z}}^{\rm post}=0.195$ reaching down to $0.051$.
Because the dense C3 core occupies the strip $a_{\perp}\simeq 0.30$--$0.40$, $45$ C2 members fall below it and only $7$ above it.
The $7$ members above the core retain prior-scale widths $\sigma_{a_{\perp}}^{\rm post}=0.27$--$0.30$ and enter C2 in part through their near-zero $a_{z}$.
Two effects can place the remaining members below the core.
First, C2 includes events with low posterior median spin magnitudes, such as GW250114\_082203 at $|a|\simeq 0.11$--$0.12$, GW230814\_230901, and the GW190814\_211039 primary at $|a|\simeq 0.03$.
Second, because $p(a_{z},a_{\perp})\propto a_{\perp}/(a_{z}^2+a_{\perp}^2)$ couples $|a_{z}|$ and $a_{\perp}$, constraining $|a_{z}|$ near zero lowers the conditional prior median of $a_{\perp}$ to $0.131$ for $|a_{z}|\le 0.05$ and $0.182$ for $|a_{z}|\le 0.10$.
Component C2 can thus include both slowly spinning BHs and BHs whose low $a_{\perp}$ medians follow from the prior once $a_{z}$ is pinned near zero.

\textbf{Broad-spin component C4.}
Component C4 contains $64$ BHs, or $12\%$ of the catalog, and extends to the highest masses.
Its members have median mass $M=46.5\,M_{\odot}$ spanning $14.8$ to $97.9\,M_{\odot}$, and include both components of GW231123\_135430 at $135.6$ and $105.6\,M_{\odot}$.
Aligned spins center on $a_{z}\simeq +0.241$ and span both signs from $-0.19$ to $+0.63$.
In-plane spins sit near $a_{\perp}\simeq 0.438$, spanning $0.34$ to $0.58$, corresponding to marginal $|a|\simeq 0.63$ and $\cos\theta\simeq +0.50$.
In Fig.~\ref{fig:k4}(b), C4 lies above and around the C2 wing and C3 core at larger total spin.
It holds all $25$ catalog BHs with $a_{z}>+0.3$, as well as the BH with the most negative median $a_{z}$, the GW191109\_010717 primary at $a_{z}=-0.44$.
Most members still have prior-scale in-plane widths, with median $\sigma_{a_{\perp}}^{\rm post}=0.245$ close to the prior value of $0.258$.
A small subset is tightly measured, such as the GW241011\_233834 primary at $\sigma_{a_{\perp}}^{\rm post}=0.076$.
Three members lie just below $14.5\,M_{\odot}$, including the $14.2\,M_{\odot}$ GW151226\_033853 primary, which joins C4 through its aligned spin $a_{z}=+0.30$.

The four components thus rest on two different kinds of separation.
C1 is divided from the massive BHs by a deep density minimum in mass, where the C1 and C3 centers differ by about $7.6$ times the typical single-BH mass uncertainty.
By contrast, C2, C3, and C4 overlap beneath the same massive peak: C2 and C3 differ primarily in spin, whereas C4 combines larger spins with an extended high-mass tail. Single-BH spin posteriors are typically broader than the spin offsets between component centers.
The fitted $a_{\perp}$ width of C3 is $0.031$, eight times narrower than its members' typical posterior width of $0.260$.
Moreover, C3 sits near the prior median, and part of the low $a_{\perp}$ in C2 can follow from the prior.
A mixture fitted to point medians cannot tell whether such spin groupings would persist once each BH carries its full posterior.
We therefore test both separations against joint posterior draws in Sec.~\ref{subsec:stability}.

\subsection{Posterior-draw stability and single-object spin resolution}
\label{subsec:stability}

To separate finite-sample noise from measurement uncertainty, we first test $100$ random $80\%$ event subsamples without replacement on posterior medians.
In each subsample, we restandardize on the training events, refit the $K=4$ model, and assign labels to all BHs.
Because component labels can switch between fits, we match the four refitted components one-to-one to C1--C4 using the Hungarian algorithm~\cite{Kuhn:1955}.
We measure label agreement by the Jaccard overlap $J=|A\cap B|/|A\cup B|$~\cite{Jaccard:1912} between a reference set $A$ and its matched refitted set $B$.
Evaluating $J$ on the held-out $20\%$ of events gives the held-out overlap $J_{\rm held}$, and $f_{\rm rec}$ is the fraction of subsamples with $J_{\rm held}>0.5$.
As shown in Table~\ref{tab:stability}, C1, C3, and C4 stay stable with mean $J_{\rm held}=0.86$--$0.94$ and $f_{\rm rec}\ge 0.99$.
The smaller C2 wing is less stable, with $J_{\rm held}=0.65$ and $f_{\rm rec}=0.70$.
Point medians, however, hide single-event measurement uncertainty and compress weakly constrained spins toward the prior center.
To test which structures survive posterior uncertainty, we build $200$ posterior-draw catalogs by taking one random posterior sample from each of the $281$ events.
For every binary, both BHs use the same sample index to preserve their chirp-mass and $\chi_{\rm eff}$ correlations.

\begin{table}[tb]
\footnotesize
\caption{Component stability and single-object spin distance for the $K=4$ Cartesian GMM.
Column 2 lists the mean held-out Jaccard overlap $J_{\rm held}$ and recovery fraction $f_{\rm rec}$ with $J_{\rm held}>0.5$ across $100$ event-grouped $80\%$ subsamples.
Column 3 lists the full-catalog overlap $J_{\rm post}$ and recovery fraction $f_{\rm rec}^{\rm post}$ with $J_{\rm post}>0.5$ across $100$ refitted posterior-draw catalogs.
Column 4 gives the median spin distance $s_{\rm med}^{\rm spin}$ from Eq.~\eqref{eq:si_spin} and the fraction with $s_i^{\rm spin}\ge 2$.}
\label{tab:stability}
\begin{ruledtabular}
\begin{tabular}{cccc}
 & Subsampling & PE-draw refit & Spin distance \\
$k$ & $J_{\rm held}\,(f_{\rm rec})$ & $J_{\rm post}\,(f_{\rm rec}^{\rm post})$ & $s_{\rm med}^{\rm spin}\,[f\!\ge\!2]$ \\
\hline
1 & $0.92\,(1.00)$ & $0.47\,(0.45)$ & $0.33\,[0.02]$ \\
2 & $0.65\,(0.70)$ & $0.13\,(0.00)$ & $0.52\,[0.08]$ \\
3 & $0.94\,(1.00)$ & $0.41\,(0.19)$ & $0.43\,[0.00]$ \\
4 & $0.86\,(0.99)$ & $0.12\,(0.00)$ & $1.06\,[0.17]$ \\
\end{tabular}
\end{ruledtabular}
\end{table}

In these $200$ posterior-draw catalogs, most BHs stay on the side of $14.5\,M_{\odot}$ associated with their component.
More than half of the BHs in both C1 and C2--C4 never cross this boundary in any catalog.
In C1, $75\%$ of members stay below $14.5\,M_{\odot}$ in at least $90\%$ of the catalogs.
In C2--C4, $92\%$ of members, or $391$ of $423$ BHs, stay above $14.5\,M_{\odot}$ in at least $90\%$ of the catalogs.
By contrast, refitting the $K=4$ model on a $100$-catalog subset breaks the massive spin grouping.
For each refitted catalog, we match its four components back to C1--C4 across all $554$ BHs to obtain the overlap $J_{\rm post}$ and the recovery fraction $f_{\rm rec}^{\rm post}$ with $J_{\rm post}>0.5$, listed in Table~\ref{tab:stability}.
Mean overlap and recovery drop to $J_{\rm post}=0.13$ and $f_{\rm rec}^{\rm post}=0.00$ for C2, $0.41$ and $0.19$ for C3, and $0.12$ and $0.00$ for C4.
Even C1 drops to $J_{\rm post}=0.47$ and $f_{\rm rec}^{\rm post}=0.45$.
Once posterior samples erase the narrow median spike of C3, forcing four components splits the low-mass group along its broad spins.
Repeating CV on a $15$-catalog subset also fails to recover $K=4$, giving $K_{\rm ref}\in\{2,3,5,6\}$.
When individual spins spread across their broad posteriors, the Gaussian mixture no longer settles on a fixed component count.
Together, these tests show that the C2--C4 split is a feature of the point medians and does not establish three resolved spin groups.

\begin{figure*}[tbp]
    \centering
    \includegraphics[width=\textwidth]{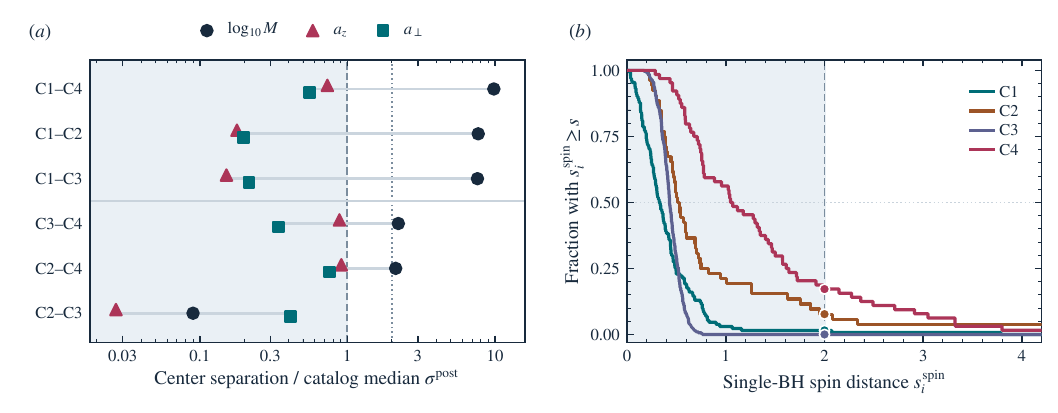}
    \caption{Mass and spin resolution diagnostics for the $K=4$ Cartesian GMM.
    Panel (a) shows pairwise separations between member-median centers in $\log_{10}M$, $a_{z}$, and $a_{\perp}$, divided by the catalog median single-BH posterior standard deviation in each coordinate.
    The horizontal rule separates cross-valley pairs above from within-massive pairs below.
    Shading marks separations below one typical width, while dashed and dotted vertical lines mark one and two widths.
    Every spin offset stays below one width, whereas cross-valley mass offsets reach $7.6$--$9.8$ widths.
    Panel (b) shows the fraction of BHs in each component whose spin distance $s_i^{\rm spin}$ from Eq.~\eqref{eq:si_spin} reaches at least $s$.
    Shading marks $s<2$, the vertical dashed line and filled circles mark the fractions at $s_i^{\rm spin}\ge 2$, and the horizontal dotted line at $0.5$ locates component medians.}
    \label{fig:ruler}
\end{figure*}

Comparing component separations against typical single-BH measurement widths explains why the mass split survives while the spin split breaks down.
In Fig.~\ref{fig:ruler}(a), we divide the pairwise coordinate offsets between the reference C1--C4 member-median centers by the median single-BH posterior standard deviation from Sec.~\ref{subsec:diagnostics}.
Across all $554$ BHs, these typical widths are $\sigma_{\log_{10}M}^{\rm post}=0.073$, $\sigma_{a_{z}}^{\rm post}=0.260$, and $\sigma_{a_{\perp}}^{\rm post}=0.257$.
In $\log_{10}M$, C1 sits $7.6$--$9.8$ typical widths below C2--C4.
Within the massive complex, C2 and C3 differ by only $0.09$ typical widths.
Component C4 sits $2.1$--$2.2$ typical widths above C2 and C3, reflecting its high-mass tail rather than a separate peak.
In both $a_{z}$ and $a_{\perp}$, however, every pairwise center offset lies between $0.03$ and $0.91$ typical widths.
No pair of centers reaches even one typical spin posterior width.

Even when each BH is tested with its own spin posterior width, individual objects rarely separate from competing massive components.
Each BH $i$ has posterior median spin $(a_{z,i},\,a_{\perp,i})$ and individual posterior standard deviations $\sigma_{i,a_{z}}^{\rm post}$ and $\sigma_{i,a_{\perp}}^{\rm post}$.
For each reference component $k$, let $(a_{z,k}^{\rm med},\,a_{\perp,k}^{\rm med})$ denote the median spin of its assigned members.
For a massive BH in C2--C4, we define its competing index set $\mathcal{A}(i)$ as the other two massive components in $\{2,3,4\}$.
We exclude C1 because mass already separates it from C2--C4 by at least $7.6$ typical widths.
For a low-mass BH in C1, we set $\mathcal{A}(i)=\{2,3,4\}$ to test whether low-mass BHs separate from massive components in spin alone.
We then compute the normalized spin distance from BH $i$ to each competing center in $\mathcal{A}(i)$ and take the smallest value,
\begin{equation}
s_i^{\rm spin} = \min_{k\in\mathcal{A}(i)}
\sqrt{
\left(\frac{a_{z,i}-a_{z,k}^{\rm med}}{\sigma_{i,a_{z}}^{\rm post}}\right)^{\!2}
+
\left(\frac{a_{\perp,i}-a_{\perp,k}^{\rm med}}{\sigma_{i,a_{\perp}}^{\rm post}}\right)^{\!2}
}\,.
\label{eq:si_spin}
\end{equation}
A small $s_i^{\rm spin}$ means that at least one competing massive center lies close to BH $i$ in units of its marginal spin uncertainties.
Figure~\ref{fig:ruler}(b) and Table~\ref{tab:stability} show that nearly all catalog BHs stay close to a competing massive spin center.
Median values of $s_i^{\rm spin}$ remain small, from $0.33$ in C1 and $0.43$ in C3 to $0.52$ in C2 and $1.06$ in C4.
Only $17$ of $554$ BHs, or $3.1\%$, reach $s_i^{\rm spin}\ge 2$, and only $8$ reach $s_i^{\rm spin}\ge 3$.
Those $17$ objects consist of $11$ of $64$ in C4, $4$ of $52$ in C2, $2$ of $131$ in C1, and $0$ of $307$ in C3.
Because Eq.~\eqref{eq:si_spin} uses only marginal standard deviations, we also test the full posterior samples directly.
Both C2 and C3 sit near $a_{z}=0$.
Separating an individual BH from them in aligned spin therefore requires at least ruling out  $a_{z}=0$.
Across all $554$ BHs, only $10$, or $1.8\%$, have central $90\%$ credible intervals for $a_{z}$ excluding zero.
All $10$ lie in C4, with $9$ positive and $1$ negative.
Although C4 captures all $10$ BHs with individually resolved nonzero $a_{z}$, both checks show that current single-event precision leaves nearly all BHs unresolved in spin.

This resolution limit depends on individual posterior width rather than catalog size $N$.
Enlarging the catalog at fixed sensitivity sharpens component centers, but it does not push typical BHs past a fixed threshold in $s_i^{\rm spin}$.
Between C4 and either C2 or C3, the aligned-spin center offset is $0.23$--$0.24$, while typical BHs in C3 and C4 have $\sigma_{a_{z}}^{\rm post}\simeq 0.27$--$0.28$.
Separating these centers by twice the posterior width therefore requires shrinking individual $a_{z}$ widths to about $0.12$, or by a factor of two to three.
By the same criterion, separating C2 from C3 in $a_{\perp}$ (offset $0.106$) would require even tighter in-plane constraints ($\sigma_{a_{\perp}}^{\rm post}\lesssim 0.05$).

\subsection{Binary pairing across mass and spin regimes}
\label{subsec:pairing}

\begin{table}[tb]
\footnotesize
\caption{Ordered component pairing matrix for the $273$ BBH events in the $K=4$ Cartesian GMM.
Rows give the heavier primary component and columns give the lighter secondary component.
Off-diagonal entries sum to $90$ cross-component binaries, or $33.0\%$ of all BBHs.}
\label{tab:pairing}
\begin{ruledtabular}
\begin{tabular}{lccccc}
Primary/Sec. & C1 & C2 & C3 & C4 & Total \\
\hline
C1 & 52 & 0 & 0 & 0 & 52 \\
C2 & 11 & 4 & 30 & 0 & 45 \\
C3 & 3 & 0 & 118 & 1 & 122 \\
C4 & 8 & 0 & 37 & 9 & 54 \\
\hline
Total & 74 & 4 & 185 & 10 & 273 \\
\end{tabular}
\end{ruledtabular}
\end{table}

We now pair the individual BH labels back into the $273$ BBH events, omitting the $8$ single-BH systems.
Table~\ref{tab:pairing} counts each ordered pair by its heavier primary component and lighter secondary component.
Across all $273$ BBHs, $183$ binaries share the same component label and $90$, or $33.0\%$, combine different components.
To test against random label pairing, we keep the primary labels fixed and shuffle the secondary labels across the $273$ binaries.
This preserves the row and column totals of Table~\ref{tab:pairing}.
Across $20\,000$ shuffles, random pairing gives $63.6\%$ cross-component binaries, far above the observed $33.0\%$.
No shuffle reaches the observed fraction, giving permutation $p$-value $p_{\rm perm}<10^{-4}$.
Because unconstrained shuffling across all $273$ binaries ignores the $m_1\ge m_2$ mass ordering, we also test random pairing within the $199$ massive-only BBHs .
Within these $199$ massive-only BBHs, $68$ pairs, or $34.2\%$, combine different components.
This also falls below the $42.9\%$ random-pairing expectation, again with zero hits and $p_{\rm perm}<10^{-4}$.
In near-equal-mass massive binaries, however, both BHs share the same signal-to-noise ratio and nearly equal weight in $\chi_{\rm eff}$.
These shared constraints tend to place both BHs in the same component, reinforcing the massive diagonal entries of Table~\ref{tab:pairing}.
The $90$ cross-component binaries fall into two distinct regimes.
One regime pairs a massive primary with a low-mass C1 secondary, reflecting mass asymmetry.
The other pairs massive BHs across spin components, reflecting spin-precision splitting.

In the first regime, low-mass C1 BHs pair with massive primaries across the $14.5\,M_{\odot}$ mass valley.
All $52$ binaries with a C1 primary self-pair as C1+C1, as every lighter companion also stays within the low-mass group.
However, $22$ binaries pair a massive primary with a C1 secondary, consisting of $11$ C2+C1, $8$ C4+C1, and $3$ C3+C1 events.
Many of these $22$ systems are genuinely asymmetric, and $11$ have mass ratio $q=m_2/m_1<0.5$.
To separate robust cross-valley binaries from boundary cases, we check them across the $200$ posterior-draw catalogs.
Twelve of the $22$ binaries keep their primary above $14.5\,M_{\odot}$ and secondary below it in at least $90\%$ of the catalogs.
These $12$ confirmed cross-valley pairs consist of $7$ C2+C1, $4$ C4+C1, and $1$ C3+C1 event.
Well-known examples include GW190412\_053044~\cite{LIGOScientific:2020stg} and GW241011\_233834~\cite{LIGOScientific:2025brd}.
The other $10$ massive+C1 binaries sit closer to the $14.5\,M_{\odot}$ boundary.
For example, GW151226\_033853 pairs $14.2$ and $7.5\,M_{\odot}$ BHs and splits across $14.5\,M_{\odot}$ in only $45\%$ of the catalogs.
Its primary enters C4 through its aligned spin $a_{z}=+0.30$ rather than a large mass.
Even in these cross-valley pairs, spin precision already shapes the primary label.
Only $3$ of the $22$ binaries have a C3 primary, even though C3 holds most massive BHs.
At small $q$, the heavier primary dominates $\chi_{\rm eff}$ and can have a tighter $a_{z}$ constraint~\cite{Purrer:2015nkh}.
This can pull near-zero-$a_{z}$ primaries into C2 and high-spin primaries into C4, leaving few in the massive core C3.

In the second regime, all $68$ massive cross-component binaries involve C3, with zero C2+C4 or C4+C2 pairs.
Almost all of them are one-sided.
Of the $68$ pairs, $67$ place the heavier primary outside C3 and the lighter companion inside it.
They consist of $30$ C2+C3 against zero C3+C2 pairs, and $37$ C4+C3 against one C3+C4 pair.
At first glance, this $67$ against $1$ split looks like a spin-pairing rule, yet it is consistent with unequal spin precision between the two BHs.
The C2+C3 pairs help illustrate this possibility because C2 and C3 share the same $32\,M_{\odot}$ mass scale.
The heavier primary carries larger weight in $\chi_{\rm eff}$ and typically has a narrower $a_{z}$ posterior.
Across the $30$ C2+C3 pairs, primaries have median $m_1=34.7\,M_{\odot}$ and $\sigma_{a_{z}}^{\rm post}=0.211$.
Their lighter companions have median $m_2=24.3\,M_{\odot}$ and wider posteriors at $\sigma_{a_{z}}^{\rm post}=0.272$.
Tighter constraints may help the heavier primary exit the massive core C3 into C2, while the less-constrained companion stays inside C3.
In the $37$ C4+C3 pairs, this same precision contrast acts together with the higher mass scale of C4.
Primaries have median $m_1=51.6\,M_{\odot}$ and $\sigma_{a_{z}}^{\rm post}=0.277$, while companions have median $m_2=29.3\,M_{\odot}$ and $\sigma_{a_{z}}^{\rm post}=0.326$.
Both effects may favor placing the heavier BH in C4 and leaving the lighter companion in C3.
The same $\chi_{\rm eff}$ constraint may also contribute to the absence of C2+C4 and C4+C2 pairs.
Separating two BHs of the same binary into C2 and C4 depends on their posterior medians, which need not both be tightly constrained.
Unequal-mass pairs can leave the lighter BH in C3, while near-equal-mass pairs can pull both BHs together.

Taken together, our empirical analysis shows that the $K=4$ decomposition of GWTC-5.0 separates cleanly along mass and spin.
The bimodal mass division across $14.5\,M_{\odot}$ is robustly supported by the catalog data.
By contrast, the three-way spin split above $14.5\,M_{\odot}$ reflects prior compression and current measurement precision rather than three resolved spin subpopulations.
\section{Discussion}
\label{sec:discussion}

The empirical features from Sec.~\ref{sec:result} fit naturally into proposed BBH formation pathways.
Below $14.5\,M_{\odot}$, component C1 lies near the $\sim 10\,M_{\odot}$ primary-mass peak seen in GWTC analyses~\cite{LIGOScientific:2025pvj,LIGOScientific:2026ctl}.
This also matches bimodal-formation stellar models predicting an individual-BH peak near $9\,M_{\odot}$ below an $11$--$16\,M_{\odot}$ dearth~\cite{BimodalBH:2026}.
C1's mildly positive median $a_{z}$ and scarcity of strongly negative $a_{z}$ medians are consistent with isolated binary evolution, where spins typically stay aligned with the orbit~\cite{Mandel:2018hfr}.
Across the valley, binary pairing isolates $12$ confirmed cross-valley systems with $\sim 10\,M_{\odot}$ secondaries.
Three of their C4+C1 primaries sit near $18.6$--$19.9\,M_{\odot}$, roughly twice the $9\,M_{\odot}$ peak.
In isolated binaries, tidal spin-up after stable mass transfer can produce such unequal-mass high-spin primaries~\cite{Olejak:2024qxr}.
Alternatively, these primaries could be merger remnants paired with first-generation companions~\cite{Gerosa:2021mno}, consistent with proposed low-mass hierarchical populations~\cite{Plunkett:2026pxt,LIGOScientific:2026ctl,SmokingGun:2026}.

C2 and C3 hold $65\%$ of all $554$ catalog BHs, with median masses near the $30$--$35\,M_{\odot}$ primary-mass feature~\cite{BinnedGP:2026,CompactPeaks:2026,MidThirties:2025}.
Loud or highly asymmetric C2 events, including GW250114\_082203~\cite{LIGOScientific:2025rid}, GW230814\_230901~\cite{LIGOScientific:2025slb,LIGOScientific:2025cmm}, and the GW190814\_211039 primary~\cite{LIGOScientific:2020zkf}, favor low spins under the adopted PE priors.
Such slow spins agree with efficient angular-momentum transport~\cite{Fuller:2019sxi,Mandel:2018hfr}. For nearly equal masses, low spins of both components favor weak gravitational-wave recoil kicks, aiding retention in star clusters~\cite{Rodriguez:2019huv,Baibhav:2020xdf}.
Because C3 holds nearly six times as many BHs at prior-scale widths, however, the overall low-spin share of this peak remains unresolved.

At higher masses, C4 centers at $46.5\,M_{\odot}$ with median $|a|\simeq 0.63$. Although C4 is not a resolved spin cluster on its own, this median lies near the spin scale of hierarchical merger remnants~\cite{Fishbach:2017dwv,Gerosa:2021mno}.
C4 also follows the qualitative rise in spin magnitude at high mass seen in population studies~\cite{MassDepSpin:2026,TwoPopSpin:2024}.
For GW231123\_135430~\cite{LIGOScientific:2025rsn}, the estimated remnant recoil~\cite{KickRetention:2026} would hinder retention in typical globular clusters. Recoil also limits hierarchical growth in models of 47~Tuc~\cite{ClusterRetain:2026}, consistent with the low escape speeds of present-day globular clusters~\cite{Catastrophe:2022}.
Within C4, positive $a_{z}$ medians outnumber negative ones. The positive cases include $9$ of the $10$ BHs excluding $a_{z}=0$, while the GW191109\_010717 primary has a negative median $a_{z}$.
This positive preference does not directly prove intrinsic alignment, because positive $\chi_{\rm eff}$ can lengthen the inspiral and enlarge the sensitive detection volume~\cite{Ng:2018gqa}.
Both AGN disks~\cite{Stone:2016wzz,AGNHier:2026} and chemically homogeneous evolution~\cite{Mandel:2015qlu} can also produce massive spin-aligned BBHs, while stable mass transfer can yield positive $\chi_{\rm eff}$ in unequal-mass systems~\cite{Olejak:2024qxr} and gas accretion in young star clusters can spin up massive BHs without requiring alignment~\cite{AccretionSpin:2026}.
A joint spatial-correlation and hierarchical population analysis with the Quaia catalog of unobscured AGN, however, cannot exclude zero AGN fraction~\cite{AGNFracCross:2026}, though its posteriors peak above zero.

Hierarchical Bayesian studies use PE posterior samples with selection corrections to infer intrinsic binary subpopulations~\cite{Mandel:2018mve,BinnedGP:2026,ModelAgnostic4D:2026,MultiMix:2026}.
Inferred subpopulation counts are therefore not directly interchangeable with the number of components in an unweighted catalog GMM.
Even so, recent GWTC-4.0 and GWTC-5.0 mixture models recover three to four binary subpopulations qualitatively parallel to our empirical mass and spin regimes~\cite{RJMCMCSub:2026,Ray:2026uur,ThreeSpinPop:2026,Guttman:2026}.
In particular, a four-subpopulation GWTC-5.0 model finds a $\sim 10\,M_{\odot}$ peak supplying $\sim 70\%$ of intrinsic BBH mergers alongside an unequal-mass branch~\cite{Guttman:2026}.
Its other two groups are a $30$--$35\,M_{\odot}$ low-spin peak and a high-mass spinning tail.
Because detectors observe heavier binaries over a much larger volume, that $\sim 70\%$ intrinsic share is expected to be smaller in the detected catalog~\cite{Mandel:2018hfr}.
In our unweighted sample, C1 accounts for $19\%$ of BBHs as C1+C1 pairs and $24\%$ of all BHs.
Our $12$ confirmed cross-valley binaries resemble the unequal-mass branch in component masses~\cite{Guttman:2026}.
Methodologically, our results also extend earlier mock-catalog GMM clustering~\cite{GMMClust:2019} by revealing a real-data prior-compression barrier that the earlier simulations did not test.

Overall, an individual-BH GMM provides a direct, low-assumption summary of the detected catalog before introducing population models.
In GWTC-5.0, it recovers the bimodal mass structure across $14.5\,M_{\odot}$ and highlights concrete subsets such as the $12$ cross-valley binaries, loud events with low spin medians near $32\,M_{\odot}$, and the broad-spin component.
Tested against joint posterior draws, it also exposes where point-median clusters are shaped by unequal measurement precision and spin-prior compression. Spin parameters inferred for individual events can depend on the PE prior~\cite{SpinPriorImpact:2026,SpinPriorVolume:2026}.
In this role, empirical clustering serves as a practical data-level check alongside selection-corrected hierarchical population inference.
\section{Conclusions}
\label{sec:conclusion}

We have mapped the empirical mass--spin structure of $554$ individual BHs across $281$ GWTC-5.0 events in Cartesian coordinates $(\log_{10}M,a_{z},a_{\perp})$.
This individual-BH framework separates data-supported catalog structure from patterns shaped by spin priors and measurement precision.
Although event-grouped CV selects $K=4$ components on posterior medians, the three-dimensional density is bimodal.
It peaks at $9.2$ and $32.1\,M_{\odot}$, with a deep valley at $14.5\,M_{\odot}$.
$75\%$ of C1 and $92\%$ of C2--C4 remain on their assigned side of $14.5\,M_{\odot}$ in at least $90\%$ of $200$ posterior-draw catalogs.
These catalogs also confirm $12$ cross-valley binaries pairing a massive primary with a low-mass companion.

Above $14.5\,M_{\odot}$, by contrast, the three overlapping components do not form three resolved spin clusters.
Weak spin constraints can help explain why $55\%$ of all BHs lie in the massive core C3 near $a_{\perp}\simeq 0.35$.
The near-zero-$a_{z}$ wing C2 and the broad-spin component C4 stand apart from this core only in point medians.
Refitting the mixture to a subset of $100$ posterior-draw catalogs breaks this split, dropping mean massive-component Jaccard overlaps to $0.12$--$0.41$.
This breakdown is consistent with individual spin posteriors that typically remain too wide to separate the massive components.
Only $3.1\%$ of BHs reach $s_i^{\rm spin}\ge 2$, and only $1.8\%$ exclude $a_{z}=0$ at $90\%$ credibility.
The same precision limit can also affect binary pairing when individual labels are combined into BBHs.
Of the $68$ massive cross-component pairs, $67$ place the heavier primary outside C3 and the lighter companion inside it.
This asymmetry is consistent with narrower primary $a_{z}$ posteriors under $\chi_{\rm eff}$ mass weighting together with the higher mass scale of C4.
Unequal measurement precision and mass-scale differences can therefore mimic a strong spin-pairing rule when clustering point medians.

These findings also set a quantitative benchmark for resolving massive-BH spin classes.
Enlarging the catalog at fixed detector sensitivity sharpens population centers, but it does not overcome the single-BH spin ceiling.
Separating C4 from the near-zero-$a_{z}$ components in $a_{z}$ by two typical posterior widths requires shrinking typical individual $a_{z}$ widths by a factor of two to three, to about $0.12$.
The current posterior widths alone do not determine the required gain in single-event signal-to-noise ratio.
Resolving individual spins would also benefit from breaking the $a_{1z}$--$a_{2z}$ degeneracy in near-equal-mass binaries~\cite{Purrer:2015nkh} and tightening individual $|a|$ or $a_{\perp}$ constraints near $a_{z}\simeq 0$.
Alongside higher-precision detections, this individual-BH coordinate framework can be paired with selection-weighted, full-posterior population modeling~\cite{Mandel:2018mve}.
Together, they could link the empirical catalog map established here directly to intrinsic astrophysical subpopulations.

\acknowledgments

This work was supported by the National Natural Science Foundation of China
(No. 12505080).
Yi Gong is supported by the Youth Talent Program of the Scientific
Research Plan of the Hubei Provincial Department of
Education (grant No. Q20241713).

\appendix
\section{Per-black-hole component probabilities}
\label{app:membership}

{\small
\setlength{\LTleft}{0pt}
\setlength{\LTright}{0pt}
\setlength{\tabcolsep}{4.0pt}
\renewcommand{\arraystretch}{1.05}
\setlength{\LTcapwidth}{\textwidth}
\begin{longtable*}{%
  w{l}{\dimexpr 0.20\textwidth - 2\tabcolsep - \arrayrulewidth\relax}|%
  w{c}{\dimexpr 0.10\textwidth - 2\tabcolsep\relax}%
  w{c}{\dimexpr 0.10\textwidth - 2\tabcolsep\relax}%
  w{c}{\dimexpr 0.10\textwidth - 2\tabcolsep\relax}%
  w{c}{\dimexpr 0.10\textwidth - 2\tabcolsep - \arrayrulewidth\relax}|%
  w{c}{\dimexpr 0.10\textwidth - 2\tabcolsep\relax}%
  w{c}{\dimexpr 0.10\textwidth - 2\tabcolsep\relax}%
  w{c}{\dimexpr 0.10\textwidth - 2\tabcolsep\relax}%
  w{c}{\dimexpr 0.10\textwidth - 2\tabcolsep\relax}%
}
\caption{Reference $K=4$ GMM responsibilities $P_{ik}$ for all $554$ catalog BHs.
Rows are grouped by the assigned component C1--C4; each group band gives the number of BHs.
The left block lists primary BH (BH~1) and the right block lists secondary BH (BH~2); dashes (--) mark a BH that is not assigned to the group shown.
Each block gives the four probabilities $P_{i1}$--$P_{i4}$.
}\label{tab:app-membership}\\
\hline
\rowcolor{white} & \multicolumn{4}{c|}{\textbf{BH 1}} & \multicolumn{4}{c}{\textbf{BH 2}} \\
\cline{2-9}
\rowcolor{white} Event & $P_{i1}$ & $P_{i2}$ & $P_{i3}$ & $P_{i4}$ & $P_{i1}$ & $P_{i2}$ & $P_{i3}$ & $P_{i4}$ \\
\hline
\endfirsthead
\multicolumn{9}{@{}l}{\footnotesize\itshape Table~\ref{tab:app-membership} (continued)}\\
\hline
\rowcolor{white} & \multicolumn{4}{c|}{\textbf{BH 1}} & \multicolumn{4}{c}{\textbf{BH 2}} \\
\cline{2-9}
\rowcolor{white} Event & $P_{i1}$ & $P_{i2}$ & $P_{i3}$ & $P_{i4}$ & $P_{i1}$ & $P_{i2}$ & $P_{i3}$ & $P_{i4}$ \\
\hline
\endhead
\hline
\multicolumn{9}{@{}r}{\footnotesize\itshape continued}\\
\endfoot
\hline
\endlastfoot
\rowcolor{gray!25} \multicolumn{9}{l}{\textbf{C1} (131 BHs)} \\*
\hline
\rowcolor{white} GW151226\_033853 & -- & -- & -- & -- & 0.997 & 0.000 & 0.001 & 0.001 \\
\rowcolor{gray!14} GW170608\_020116 & 0.998 & 0.000 & 0.000 & 0.002 & 0.999 & 0.000 & 0.000 & 0.001 \\
\rowcolor{white} GW190412\_053044 & -- & -- & -- & -- & 0.996 & 0.000 & 0.002 & 0.002 \\
\rowcolor{gray!14} GW190512\_180714 & -- & -- & -- & -- & 0.700 & 0.002 & 0.278 & 0.020 \\
\rowcolor{white} GW190707\_093326 & 0.996 & 0.003 & 0.000 & 0.002 & 0.998 & 0.000 & 0.000 & 0.001 \\
\rowcolor{gray!14} GW190708\_232457 & -- & -- & -- & -- & 0.993 & 0.000 & 0.003 & 0.004 \\
\rowcolor{white} GW190720\_000836 & 0.967 & 0.000 & 0.000 & 0.033 & 0.978 & 0.000 & 0.001 & 0.021 \\
\rowcolor{gray!14} GW190725\_174728 & 0.940 & 0.001 & 0.047 & 0.012 & 0.994 & 0.000 & 0.001 & 0.005 \\
\rowcolor{white} GW190728\_064510 & 0.993 & 0.000 & 0.000 & 0.007 & 0.998 & 0.000 & 0.000 & 0.002 \\
\rowcolor{gray!14} GW190828\_065509 & -- & -- & -- & -- & 0.948 & 0.000 & 0.045 & 0.007 \\
\rowcolor{white} GW190917\_114630 & 0.999 & 0.000 & 0.000 & 0.001 & -- & -- & -- & -- \\
\rowcolor{gray!14} GW190924\_021846 & 0.999 & 0.000 & 0.000 & 0.001 & 0.999 & 0.000 & 0.000 & 0.001 \\
\rowcolor{white} GW190930\_133541 & 0.952 & 0.000 & 0.001 & 0.047 & 0.996 & 0.000 & 0.001 & 0.004 \\
\rowcolor{gray!14} GW191103\_012549 & 0.853 & 0.000 & 0.008 & 0.138 & 0.986 & 0.000 & 0.001 & 0.012 \\
\rowcolor{white} GW191105\_143521 & 0.999 & 0.000 & 0.000 & 0.001 & 0.999 & 0.000 & 0.000 & 0.001 \\
\rowcolor{gray!14} GW191113\_071753 & -- & -- & -- & -- & 0.998 & 0.000 & 0.000 & 0.002 \\
\rowcolor{white} GW191126\_115259 & 0.896 & 0.000 & 0.006 & 0.098 & 0.991 & 0.000 & 0.002 & 0.008 \\
\rowcolor{gray!14} GW191129\_134029 & 0.999 & 0.000 & 0.000 & 0.001 & 0.999 & 0.000 & 0.000 & 0.001 \\
\rowcolor{white} GW191204\_171526 & 0.964 & 0.000 & 0.018 & 0.018 & 0.991 & 0.000 & 0.001 & 0.008 \\
\rowcolor{gray!14} GW191216\_213338 & 0.998 & 0.000 & 0.000 & 0.002 & 0.998 & 0.000 & 0.000 & 0.002 \\
\rowcolor{white} GW200105\_162426 & 0.999 & 0.000 & 0.000 & 0.000 & -- & -- & -- & -- \\
\rowcolor{gray!14} GW200115\_042309 & 0.994 & 0.000 & 0.000 & 0.006 & -- & -- & -- & -- \\
\rowcolor{white} GW200202\_154313 & 0.999 & 0.000 & 0.000 & 0.001 & 0.999 & 0.000 & 0.000 & 0.001 \\
\rowcolor{gray!14} GW200208\_222617 & -- & -- & -- & -- & 0.703 & 0.001 & 0.276 & 0.020 \\
\rowcolor{white} GW200316\_215756 & 0.994 & 0.000 & 0.000 & 0.006 & 0.996 & 0.000 & 0.001 & 0.003 \\
\rowcolor{gray!14} GW230518\_125908 & 1.000 & 0.000 & 0.000 & 0.000 & -- & -- & -- & -- \\
\rowcolor{white} GW230529\_181500 & 0.977 & 0.000 & 0.000 & 0.023 & -- & -- & -- & -- \\
\rowcolor{gray!14} GW230605\_065343 & -- & -- & -- & -- & 0.959 & 0.000 & 0.035 & 0.006 \\
\rowcolor{white} GW230627\_015337 & 1.000 & 0.000 & 0.000 & 0.000 & 0.999 & 0.000 & 0.000 & 0.001 \\
\rowcolor{gray!14} GW230630\_234532 & 0.999 & 0.000 & 0.000 & 0.001 & 0.998 & 0.000 & 0.000 & 0.001 \\
\rowcolor{white} GW230706\_104333 & 0.478 & 0.000 & 0.218 & 0.304 & 0.931 & 0.000 & 0.029 & 0.040 \\
\rowcolor{gray!14} GW230729\_082317 & 0.993 & 0.000 & 0.001 & 0.006 & 0.997 & 0.000 & 0.002 & 0.002 \\
\rowcolor{white} GW230731\_215307 & 0.997 & 0.000 & 0.000 & 0.003 & 0.995 & 0.000 & 0.002 & 0.003 \\
\rowcolor{gray!14} GW230904\_051013 & 0.999 & 0.000 & 0.000 & 0.001 & 0.999 & 0.000 & 0.000 & 0.001 \\
\rowcolor{white} GW230927\_153832 & -- & -- & -- & -- & 0.350 & 0.293 & 0.304 & 0.053 \\
\rowcolor{gray!14} GW231018\_233037 & 0.997 & 0.001 & 0.000 & 0.002 & 0.997 & 0.000 & 0.002 & 0.002 \\
\rowcolor{white} GW231020\_142947 & 0.980 & 0.000 & 0.001 & 0.019 & 0.998 & 0.000 & 0.001 & 0.002 \\
\rowcolor{gray!14} GW231104\_133418 & 0.989 & 0.000 & 0.002 & 0.009 & 0.992 & 0.000 & 0.003 & 0.005 \\
\rowcolor{white} GW231110\_040320 & -- & -- & -- & -- & 0.825 & 0.000 & 0.111 & 0.065 \\
\rowcolor{gray!14} GW231113\_200417 & 0.961 & 0.000 & 0.025 & 0.014 & 0.996 & 0.000 & 0.001 & 0.003 \\
\rowcolor{white} GW231114\_043211 & -- & -- & -- & -- & 0.994 & 0.000 & 0.004 & 0.002 \\
\rowcolor{gray!14} GW231118\_005626 & -- & -- & -- & -- & 0.954 & 0.000 & 0.009 & 0.037 \\
\rowcolor{white} GW231118\_090602 & 0.932 & 0.000 & 0.051 & 0.016 & 0.997 & 0.000 & 0.002 & 0.002 \\
\rowcolor{gray!14} GW231223\_075055 & 0.861 & 0.000 & 0.122 & 0.017 & 0.998 & 0.000 & 0.001 & 0.001 \\
\rowcolor{white} GW231223\_202619 & 0.997 & 0.000 & 0.001 & 0.003 & 0.994 & 0.000 & 0.003 & 0.004 \\
\rowcolor{gray!14} GW231224\_024321 & 0.998 & 0.000 & 0.000 & 0.002 & 0.999 & 0.000 & 0.000 & 0.001 \\
\rowcolor{white} GW240413\_022019 & 0.999 & 0.000 & 0.000 & 0.001 & 0.998 & 0.000 & 0.000 & 0.002 \\
\rowcolor{gray!14} GW240428\_225440 & -- & -- & -- & -- & 0.835 & 0.061 & 0.074 & 0.030 \\
\rowcolor{white} GW240507\_041632 & -- & -- & -- & -- & 0.985 & 0.000 & 0.011 & 0.004 \\
\rowcolor{gray!14} GW240512\_024139 & 0.948 & 0.000 & 0.033 & 0.019 & 0.994 & 0.000 & 0.001 & 0.005 \\
\rowcolor{white} GW240520\_213616 & 0.998 & 0.001 & 0.000 & 0.002 & 0.997 & 0.000 & 0.002 & 0.002 \\
\rowcolor{gray!14} GW240526\_093944 & -- & -- & -- & -- & 0.995 & 0.000 & 0.003 & 0.002 \\
\rowcolor{white} GW240527\_230910 & -- & -- & -- & -- & 0.853 & 0.000 & 0.121 & 0.026 \\
\rowcolor{gray!14} GW240530\_012417 & 0.979 & 0.010 & 0.002 & 0.009 & 0.914 & 0.000 & 0.000 & 0.086 \\
\rowcolor{white} GW240601\_231004 & 0.978 & 0.000 & 0.015 & 0.007 & 0.996 & 0.000 & 0.002 & 0.002 \\
\rowcolor{gray!14} GW240622\_004008 & -- & -- & -- & -- & 0.898 & 0.000 & 0.020 & 0.082 \\
\rowcolor{white} GW240627\_131622 & 0.914 & 0.008 & 0.056 & 0.022 & 0.998 & 0.000 & 0.001 & 0.001 \\
\rowcolor{gray!14} GW240629\_145256 & 0.998 & 0.001 & 0.000 & 0.001 & 0.999 & 0.000 & 0.000 & 0.001 \\
\rowcolor{white} GW240825\_055146 & 0.668 & 0.001 & 0.309 & 0.023 & 0.995 & 0.000 & 0.003 & 0.002 \\
\rowcolor{gray!14} GW240830\_211120 & 0.997 & 0.001 & 0.000 & 0.002 & 0.997 & 0.000 & 0.002 & 0.002 \\
\rowcolor{white} GW240910\_103535 & 0.998 & 0.000 & 0.000 & 0.002 & 0.997 & 0.000 & 0.000 & 0.003 \\
\rowcolor{gray!14} GW240915\_001357 & 0.985 & 0.000 & 0.005 & 0.010 & 0.996 & 0.000 & 0.001 & 0.003 \\
\rowcolor{white} GW240915\_105151 & 0.954 & 0.000 & 0.036 & 0.010 & 0.995 & 0.000 & 0.002 & 0.002 \\
\rowcolor{gray!14} GW240916\_184352 & 0.990 & 0.000 & 0.007 & 0.003 & 0.997 & 0.000 & 0.002 & 0.001 \\
\rowcolor{white} GW240921\_201835 & -- & -- & -- & -- & 0.939 & 0.000 & 0.051 & 0.010 \\
\rowcolor{gray!14} GW240922\_142106 & 0.997 & 0.000 & 0.000 & 0.002 & 0.997 & 0.000 & 0.002 & 0.002 \\
\rowcolor{white} GW240925\_005809 & 0.999 & 0.000 & 0.000 & 0.000 & 0.999 & 0.000 & 0.000 & 0.001 \\
\rowcolor{gray!14} GW240930\_035959 & -- & -- & -- & -- & 0.923 & 0.000 & 0.063 & 0.014 \\
\rowcolor{white} GW241009\_084816 & -- & -- & -- & -- & 0.992 & 0.000 & 0.004 & 0.004 \\
\rowcolor{gray!14} GW241011\_233834 & -- & -- & -- & -- & 0.999 & 0.000 & 0.000 & 0.001 \\
\rowcolor{white} GW241102\_124058 & 0.999 & 0.000 & 0.000 & 0.001 & 0.998 & 0.000 & 0.000 & 0.001 \\
\rowcolor{gray!14} GW241109\_115924 & 1.000 & 0.000 & 0.000 & 0.000 & 0.999 & 0.000 & 0.000 & 0.001 \\
\rowcolor{white} GW241110\_124123 & -- & -- & -- & -- & 0.977 & 0.000 & 0.012 & 0.011 \\
\rowcolor{gray!14} GW241114\_235258 & 0.993 & 0.000 & 0.003 & 0.003 & 0.999 & 0.000 & 0.000 & 0.001 \\
\rowcolor{white} GW241130\_110422 & 0.998 & 0.000 & 0.000 & 0.001 & 0.999 & 0.000 & 0.000 & 0.001 \\
\rowcolor{gray!14} GW241225\_042553 & 0.882 & 0.000 & 0.056 & 0.062 & 0.998 & 0.000 & 0.001 & 0.002 \\
\rowcolor{white} GW241231\_054133 & 0.995 & 0.003 & 0.000 & 0.002 & 0.998 & 0.000 & 0.001 & 0.002 \\
\rowcolor{gray!14} GW250118\_055802 & 0.992 & 0.000 & 0.002 & 0.006 & 0.998 & 0.000 & 0.001 & 0.001 \\
\rowcolor{white} GW250119\_190238 & 0.997 & 0.002 & 0.000 & 0.001 & 0.997 & 0.000 & 0.000 & 0.003 \\
\hline
\rowcolor{gray!25} \multicolumn{9}{l}{\textbf{C2} (52 BHs)} \\*
\hline
\rowcolor{white} GW170104\_101158 & 0.000 & 0.497 & 0.488 & 0.015 & -- & -- & -- & -- \\
\rowcolor{gray!14} GW170809\_082821 & 0.000 & 0.549 & 0.435 & 0.016 & -- & -- & -- & -- \\
\rowcolor{white} GW170818\_022509 & 0.000 & 0.651 & 0.101 & 0.248 & -- & -- & -- & -- \\
\rowcolor{gray!14} GW190408\_181802 & 0.000 & 0.960 & 0.030 & 0.010 & -- & -- & -- & -- \\
\rowcolor{white} GW190413\_134308 & 0.000 & 0.525 & 0.000 & 0.475 & -- & -- & -- & -- \\
\rowcolor{gray!14} GW190512\_180714 & 0.001 & 0.998 & 0.000 & 0.001 & -- & -- & -- & -- \\
\rowcolor{white} GW190521\_074359 & 0.000 & 0.888 & 0.100 & 0.012 & -- & -- & -- & -- \\
\rowcolor{gray!14} GW190630\_185205 & 0.000 & 0.991 & 0.000 & 0.008 & -- & -- & -- & -- \\
\rowcolor{white} GW190708\_232457 & 0.049 & 0.945 & 0.000 & 0.006 & -- & -- & -- & -- \\
\rowcolor{gray!14} GW190814\_211039 & 0.000 & 1.000 & 0.000 & 0.000 & -- & -- & -- & -- \\
\rowcolor{white} GW190828\_065509 & 0.002 & 0.991 & 0.001 & 0.006 & -- & -- & -- & -- \\
\rowcolor{gray!14} GW190910\_112807 & 0.000 & 0.945 & 0.047 & 0.008 & 0.000 & 0.733 & 0.261 & 0.007 \\
\rowcolor{white} GW190915\_235702 & 0.000 & 0.727 & 0.001 & 0.272 & -- & -- & -- & -- \\
\rowcolor{gray!14} GW191113\_071753 & 0.000 & 0.999 & 0.000 & 0.001 & -- & -- & -- & -- \\
\rowcolor{white} GW191219\_163120 & 0.000 & 1.000 & 0.000 & 0.000 & -- & -- & -- & -- \\
\rowcolor{gray!14} GW200112\_155838 & 0.000 & 0.796 & 0.195 & 0.010 & -- & -- & -- & -- \\
\rowcolor{white} GW200129\_065458 & 0.000 & 0.477 & 0.200 & 0.323 & -- & -- & -- & -- \\
\rowcolor{gray!14} GW200208\_130117 & 0.000 & 0.685 & 0.295 & 0.019 & -- & -- & -- & -- \\
\rowcolor{white} GW200210\_092254 & 0.001 & 0.999 & 0.000 & 0.001 & -- & -- & -- & -- \\
\rowcolor{gray!14} GW230605\_065343 & 0.471 & 0.512 & 0.000 & 0.017 & -- & -- & -- & -- \\
\rowcolor{white} GW230702\_185453 & 0.000 & 0.984 & 0.008 & 0.007 & -- & -- & -- & -- \\
\rowcolor{gray!14} GW230704\_021211 & 0.000 & 0.997 & 0.001 & 0.002 & -- & -- & -- & -- \\
\rowcolor{white} GW230814\_230901 & 0.000 & 1.000 & 0.000 & 0.000 & 0.000 & 1.000 & 0.000 & 0.000 \\
\rowcolor{gray!14} GW230924\_124453 & 0.000 & 0.896 & 0.097 & 0.007 & -- & -- & -- & -- \\
\rowcolor{white} GW230927\_043729 & 0.000 & 0.545 & 0.449 & 0.006 & -- & -- & -- & -- \\
\rowcolor{gray!14} GW230927\_153832 & 0.003 & 0.984 & 0.005 & 0.008 & -- & -- & -- & -- \\
\rowcolor{white} GW231026\_130704 & 0.000 & 0.621 & 0.205 & 0.174 & -- & -- & -- & -- \\
\rowcolor{gray!14} GW231108\_125142 & 0.000 & 0.555 & 0.389 & 0.057 & -- & -- & -- & -- \\
\rowcolor{white} GW231114\_043211 & 0.046 & 0.948 & 0.000 & 0.006 & -- & -- & -- & -- \\
\rowcolor{gray!14} GW231221\_135041 & 0.000 & 0.627 & 0.003 & 0.371 & -- & -- & -- & -- \\
\rowcolor{white} GW231226\_101520 & 0.000 & 0.979 & 0.015 & 0.006 & -- & -- & -- & -- \\
\rowcolor{gray!14} GW231231\_154016 & 0.001 & 0.947 & 0.038 & 0.014 & -- & -- & -- & -- \\
\rowcolor{white} GW240109\_050431 & 0.000 & 0.942 & 0.038 & 0.020 & -- & -- & -- & -- \\
\rowcolor{gray!14} GW240414\_054515 & 0.000 & 0.598 & 0.394 & 0.008 & -- & -- & -- & -- \\
\rowcolor{white} GW240420\_175625 & 0.000 & 0.814 & 0.180 & 0.006 & -- & -- & -- & -- \\
\rowcolor{gray!14} GW240428\_225440 & 0.026 & 0.968 & 0.000 & 0.006 & -- & -- & -- & -- \\
\rowcolor{white} GW240527\_230910 & 0.000 & 0.995 & 0.002 & 0.003 & -- & -- & -- & -- \\
\rowcolor{gray!14} GW240621\_195059 & 0.000 & 0.999 & 0.000 & 0.001 & 0.000 & 0.997 & 0.001 & 0.002 \\
\rowcolor{white} GW240716\_034900 & 0.000 & 0.691 & 0.299 & 0.011 & -- & -- & -- & -- \\
\rowcolor{gray!14} GW240919\_061559 & 0.000 & 0.919 & 0.073 & 0.007 & -- & -- & -- & -- \\
\rowcolor{white} GW240921\_201835 & 0.000 & 1.000 & 0.000 & 0.000 & -- & -- & -- & -- \\
\rowcolor{gray!14} GW240930\_035959 & 0.000 & 0.999 & 0.000 & 0.001 & -- & -- & -- & -- \\
\rowcolor{white} GW240930\_234614 & 0.000 & 0.545 & 0.000 & 0.455 & -- & -- & -- & -- \\
\rowcolor{gray!14} GW241006\_015333 & 0.002 & 0.886 & 0.090 & 0.023 & -- & -- & -- & -- \\
\rowcolor{white} GW241111\_111552 & 0.002 & 0.823 & 0.134 & 0.040 & -- & -- & -- & -- \\
\rowcolor{gray!14} GW241124\_024914 & 0.000 & 0.508 & 0.480 & 0.011 & -- & -- & -- & -- \\
\rowcolor{white} GW241130\_034908 & 0.000 & 0.537 & 0.454 & 0.009 & -- & -- & -- & -- \\
\rowcolor{gray!14} GW250114\_082203 & 0.000 & 1.000 & 0.000 & 0.000 & 0.000 & 1.000 & 0.000 & 0.000 \\
\hline
\rowcolor{gray!25} \multicolumn{9}{l}{\textbf{C3} (307 BHs)} \\*
\hline
\rowcolor{white} GW150914\_095045 & 0.000 & 0.078 & 0.904 & 0.018 & 0.000 & 0.190 & 0.804 & 0.006 \\
\rowcolor{gray!14} GW151012\_095443 & 0.007 & 0.021 & 0.877 & 0.096 & 0.474 & 0.002 & 0.497 & 0.028 \\
\rowcolor{white} GW170104\_101158 & -- & -- & -- & -- & 0.001 & 0.272 & 0.710 & 0.017 \\
\rowcolor{gray!14} GW170729\_185629 & -- & -- & -- & -- & 0.000 & 0.028 & 0.960 & 0.011 \\
\rowcolor{white} GW170809\_082821 & -- & -- & -- & -- & 0.000 & 0.172 & 0.812 & 0.016 \\
\rowcolor{gray!14} GW170814\_103043 & 0.000 & 0.007 & 0.976 & 0.017 & 0.000 & 0.140 & 0.852 & 0.008 \\
\rowcolor{white} GW170818\_022509 & -- & -- & -- & -- & 0.000 & 0.075 & 0.909 & 0.016 \\
\rowcolor{gray!14} GW170823\_131358 & 0.000 & 0.112 & 0.880 & 0.008 & 0.000 & 0.167 & 0.827 & 0.007 \\
\rowcolor{white} GW190403\_051519 & -- & -- & -- & -- & 0.006 & 0.001 & 0.954 & 0.039 \\
\rowcolor{gray!14} GW190408\_181802 & -- & -- & -- & -- & 0.007 & 0.182 & 0.786 & 0.025 \\
\rowcolor{white} GW190413\_052954 & 0.000 & 0.223 & 0.772 & 0.006 & 0.000 & 0.077 & 0.914 & 0.009 \\
\rowcolor{gray!14} GW190413\_134308 & -- & -- & -- & -- & 0.000 & 0.186 & 0.805 & 0.009 \\
\rowcolor{white} GW190421\_213856 & 0.000 & 0.028 & 0.960 & 0.012 & 0.000 & 0.029 & 0.961 & 0.011 \\
\rowcolor{gray!14} GW190426\_190642 & -- & -- & -- & -- & 0.000 & 0.000 & 0.799 & 0.201 \\
\rowcolor{white} GW190503\_185404 & 0.000 & 0.068 & 0.923 & 0.010 & 0.000 & 0.191 & 0.803 & 0.006 \\
\rowcolor{gray!14} GW190513\_205428 & 0.000 & 0.000 & 0.778 & 0.222 & 0.022 & 0.012 & 0.940 & 0.026 \\
\rowcolor{white} GW190514\_065416 & 0.000 & 0.035 & 0.951 & 0.014 & 0.000 & 0.082 & 0.909 & 0.009 \\
\rowcolor{gray!14} GW190521\_030229 & -- & -- & -- & -- & 0.000 & 0.041 & 0.906 & 0.053 \\
\rowcolor{white} GW190521\_074359 & -- & -- & -- & -- & 0.000 & 0.000 & 0.936 & 0.064 \\
\rowcolor{gray!14} GW190527\_092055 & 0.000 & 0.056 & 0.918 & 0.026 & 0.002 & 0.239 & 0.737 & 0.022 \\
\rowcolor{white} GW190602\_175927 & 0.000 & 0.000 & 0.928 & 0.072 & 0.000 & 0.009 & 0.963 & 0.028 \\
\rowcolor{gray!14} GW190620\_030421 & -- & -- & -- & -- & 0.000 & 0.000 & 0.675 & 0.325 \\
\rowcolor{white} GW190630\_185205 & -- & -- & -- & -- & 0.002 & 0.001 & 0.952 & 0.045 \\
\rowcolor{gray!14} GW190701\_203306 & 0.000 & 0.026 & 0.958 & 0.016 & 0.000 & 0.120 & 0.872 & 0.008 \\
\rowcolor{white} GW190706\_222641 & -- & -- & -- & -- & 0.000 & 0.000 & 0.972 & 0.027 \\
\rowcolor{gray!14} GW190719\_215514 & -- & -- & -- & -- & 0.004 & 0.003 & 0.955 & 0.038 \\
\rowcolor{white} GW190727\_060333 & 0.000 & 0.016 & 0.910 & 0.074 & 0.000 & 0.091 & 0.900 & 0.009 \\
\rowcolor{gray!14} GW190731\_140936 & 0.000 & 0.142 & 0.843 & 0.015 & 0.000 & 0.132 & 0.861 & 0.007 \\
\rowcolor{white} GW190803\_022701 & 0.000 & 0.213 & 0.781 & 0.006 & 0.000 & 0.175 & 0.819 & 0.006 \\
\rowcolor{gray!14} GW190805\_211137 & -- & -- & -- & -- & 0.000 & 0.000 & 0.759 & 0.241 \\
\rowcolor{white} GW190828\_063405 & 0.000 & 0.000 & 0.871 & 0.129 & 0.000 & 0.106 & 0.872 & 0.021 \\
\rowcolor{gray!14} GW190915\_235702 & -- & -- & -- & -- & 0.000 & 0.088 & 0.902 & 0.009 \\
\rowcolor{white} GW190916\_200658 & 0.000 & 0.000 & 0.607 & 0.393 & 0.000 & 0.002 & 0.970 & 0.027 \\
\rowcolor{gray!14} GW190925\_232845 & 0.025 & 0.253 & 0.672 & 0.050 & 0.248 & 0.013 & 0.706 & 0.033 \\
\rowcolor{white} GW190926\_050336 & 0.000 & 0.296 & 0.698 & 0.007 & 0.000 & 0.042 & 0.943 & 0.015 \\
\rowcolor{gray!14} GW190929\_012149 & 0.000 & 0.301 & 0.634 & 0.064 & 0.000 & 0.125 & 0.867 & 0.008 \\
\rowcolor{white} GW191127\_050227 & -- & -- & -- & -- & 0.000 & 0.049 & 0.928 & 0.024 \\
\rowcolor{gray!14} GW191204\_110529 & 0.000 & 0.108 & 0.851 & 0.041 & 0.000 & 0.047 & 0.927 & 0.026 \\
\rowcolor{white} GW191215\_223052 & 0.000 & 0.293 & 0.566 & 0.140 & 0.000 & 0.016 & 0.966 & 0.017 \\
\rowcolor{gray!14} GW191222\_033537 & 0.000 & 0.290 & 0.700 & 0.010 & 0.000 & 0.323 & 0.671 & 0.006 \\
\rowcolor{white} GW191230\_180458 & 0.000 & 0.355 & 0.542 & 0.103 & 0.000 & 0.106 & 0.882 & 0.013 \\
\rowcolor{gray!14} GW200112\_155838 & -- & -- & -- & -- & 0.000 & 0.253 & 0.730 & 0.017 \\
\rowcolor{white} GW200128\_022011 & -- & -- & -- & -- & 0.000 & 0.200 & 0.779 & 0.020 \\
\rowcolor{gray!14} GW200129\_065458 & -- & -- & -- & -- & 0.000 & 0.000 & 0.935 & 0.065 \\
\rowcolor{white} GW200208\_130117 & -- & -- & -- & -- & 0.000 & 0.133 & 0.859 & 0.008 \\
\rowcolor{gray!14} GW200209\_085452 & 0.000 & 0.032 & 0.816 & 0.152 & 0.000 & 0.002 & 0.969 & 0.029 \\
\rowcolor{white} GW200216\_220804 & 0.000 & 0.005 & 0.971 & 0.024 & 0.000 & 0.078 & 0.908 & 0.014 \\
\rowcolor{gray!14} GW200219\_094415 & 0.000 & 0.029 & 0.949 & 0.022 & 0.000 & 0.065 & 0.923 & 0.011 \\
\rowcolor{white} GW200220\_061928 & -- & -- & -- & -- & 0.000 & 0.025 & 0.937 & 0.038 \\
\rowcolor{gray!14} GW200220\_124850 & 0.000 & 0.132 & 0.827 & 0.041 & 0.000 & 0.031 & 0.956 & 0.013 \\
\rowcolor{white} GW200224\_222234 & 0.000 & 0.002 & 0.972 & 0.026 & 0.000 & 0.096 & 0.896 & 0.008 \\
\rowcolor{gray!14} GW200225\_060421 & -- & -- & -- & -- & 0.044 & 0.001 & 0.903 & 0.052 \\
\rowcolor{white} GW200302\_015811 & 0.000 & 0.469 & 0.525 & 0.007 & 0.001 & 0.071 & 0.917 & 0.012 \\
\rowcolor{gray!14} GW200306\_093714 & -- & -- & -- & -- & 0.380 & 0.000 & 0.569 & 0.051 \\
\rowcolor{white} GW200308\_173609 & -- & -- & -- & -- & 0.000 & 0.081 & 0.909 & 0.010 \\
\rowcolor{gray!14} GW200311\_115853 & 0.000 & 0.270 & 0.724 & 0.006 & 0.000 & 0.244 & 0.750 & 0.006 \\
\rowcolor{white} GW200322\_091133 & 0.000 & 0.000 & 0.925 & 0.075 & 0.127 & 0.004 & 0.767 & 0.102 \\
\rowcolor{gray!14} GW230601\_224134 & 0.000 & 0.048 & 0.935 & 0.017 & 0.000 & 0.142 & 0.851 & 0.008 \\
\rowcolor{white} GW230606\_004305 & 0.000 & 0.001 & 0.962 & 0.038 & 0.000 & 0.063 & 0.925 & 0.012 \\
\rowcolor{gray!14} GW230608\_205047 & 0.000 & 0.064 & 0.926 & 0.010 & 0.000 & 0.182 & 0.812 & 0.006 \\
\rowcolor{white} GW230609\_064958 & 0.000 & 0.000 & 0.970 & 0.029 & 0.000 & 0.002 & 0.979 & 0.019 \\
\rowcolor{gray!14} GW230624\_113103 & 0.001 & 0.000 & 0.896 & 0.103 & 0.123 & 0.001 & 0.833 & 0.043 \\
\rowcolor{white} GW230628\_231200 & 0.000 & 0.301 & 0.693 & 0.006 & 0.000 & 0.132 & 0.861 & 0.007 \\
\rowcolor{gray!14} GW230630\_125806 & -- & -- & -- & -- & 0.000 & 0.005 & 0.939 & 0.056 \\
\rowcolor{white} GW230702\_185453 & -- & -- & -- & -- & 0.004 & 0.027 & 0.949 & 0.020 \\
\rowcolor{gray!14} GW230704\_021211 & -- & -- & -- & -- & 0.000 & 0.084 & 0.903 & 0.013 \\
\rowcolor{white} GW230704\_212616 & -- & -- & -- & -- & 0.000 & 0.002 & 0.972 & 0.026 \\
\rowcolor{gray!14} GW230707\_124047 & 0.000 & 0.121 & 0.869 & 0.010 & 0.000 & 0.124 & 0.868 & 0.008 \\
\rowcolor{white} GW230708\_053705 & 0.000 & 0.122 & 0.665 & 0.213 & 0.000 & 0.121 & 0.856 & 0.022 \\
\rowcolor{gray!14} GW230708\_230935 & 0.000 & 0.067 & 0.908 & 0.025 & 0.000 & 0.177 & 0.817 & 0.006 \\
\rowcolor{white} GW230709\_122727 & 0.000 & 0.015 & 0.971 & 0.014 & 0.000 & 0.123 & 0.869 & 0.008 \\
\rowcolor{gray!14} GW230712\_090405 & -- & -- & -- & -- & 0.166 & 0.001 & 0.702 & 0.132 \\
\rowcolor{white} GW230723\_101834 & 0.000 & 0.000 & 0.550 & 0.450 & 0.129 & 0.000 & 0.519 & 0.352 \\
\rowcolor{gray!14} GW230726\_002940 & 0.000 & 0.286 & 0.708 & 0.006 & 0.000 & 0.151 & 0.842 & 0.007 \\
\rowcolor{white} GW230803\_033412 & 0.000 & 0.010 & 0.922 & 0.067 & 0.000 & 0.166 & 0.827 & 0.007 \\
\rowcolor{gray!14} GW230805\_034249 & 0.000 & 0.280 & 0.549 & 0.171 & 0.000 & 0.094 & 0.895 & 0.011 \\
\rowcolor{white} GW230806\_204041 & 0.000 & 0.012 & 0.973 & 0.014 & 0.000 & 0.146 & 0.847 & 0.007 \\
\rowcolor{gray!14} GW230811\_032116 & 0.000 & 0.112 & 0.872 & 0.015 & 0.000 & 0.073 & 0.917 & 0.010 \\
\rowcolor{white} GW230814\_061920 & 0.000 & 0.003 & 0.946 & 0.051 & 0.000 & 0.143 & 0.850 & 0.007 \\
\rowcolor{gray!14} GW230819\_171910 & -- & -- & -- & -- & 0.000 & 0.206 & 0.781 & 0.013 \\
\rowcolor{white} GW230820\_212515 & -- & -- & -- & -- & 0.000 & 0.001 & 0.969 & 0.030 \\
\rowcolor{gray!14} GW230824\_033047 & 0.000 & 0.138 & 0.851 & 0.010 & 0.000 & 0.225 & 0.770 & 0.006 \\
\rowcolor{white} GW230825\_041334 & -- & -- & -- & -- & 0.000 & 0.008 & 0.960 & 0.031 \\
\rowcolor{gray!14} GW230831\_015414 & 0.000 & 0.242 & 0.692 & 0.066 & 0.000 & 0.195 & 0.794 & 0.010 \\
\rowcolor{white} GW230911\_195324 & 0.000 & 0.228 & 0.760 & 0.013 & 0.000 & 0.051 & 0.938 & 0.011 \\
\rowcolor{gray!14} GW230914\_111401 & 0.000 & 0.042 & 0.651 & 0.307 & 0.000 & 0.001 & 0.942 & 0.058 \\
\rowcolor{white} GW230919\_215712 & 0.001 & 0.000 & 0.826 & 0.174 & 0.006 & 0.000 & 0.941 & 0.053 \\
\rowcolor{gray!14} GW230920\_071124 & 0.000 & 0.197 & 0.797 & 0.006 & 0.000 & 0.102 & 0.889 & 0.009 \\
\rowcolor{white} GW230922\_020344 & 0.000 & 0.191 & 0.801 & 0.008 & 0.000 & 0.175 & 0.819 & 0.007 \\
\rowcolor{gray!14} GW230922\_040658 & -- & -- & -- & -- & 0.000 & 0.000 & 0.825 & 0.175 \\
\rowcolor{white} GW230924\_124453 & -- & -- & -- & -- & 0.000 & 0.248 & 0.742 & 0.010 \\
\rowcolor{gray!14} GW230927\_043729 & -- & -- & -- & -- & 0.000 & 0.252 & 0.742 & 0.006 \\
\rowcolor{white} GW230928\_215827 & -- & -- & -- & -- & 0.000 & 0.023 & 0.964 & 0.013 \\
\rowcolor{gray!14} GW230930\_110730 & 0.000 & 0.415 & 0.578 & 0.007 & 0.000 & 0.140 & 0.852 & 0.008 \\
\rowcolor{white} GW231001\_140220 & 0.000 & 0.026 & 0.935 & 0.038 & 0.000 & 0.148 & 0.844 & 0.008 \\
\rowcolor{gray!14} GW231004\_232346 & 0.000 & 0.028 & 0.949 & 0.023 & 0.000 & 0.169 & 0.823 & 0.008 \\
\rowcolor{white} GW231005\_021030 & 0.000 & 0.000 & 0.506 & 0.494 & 0.000 & 0.084 & 0.903 & 0.013 \\
\rowcolor{gray!14} GW231005\_091549 & 0.000 & 0.230 & 0.764 & 0.006 & 0.000 & 0.054 & 0.934 & 0.011 \\
\rowcolor{white} GW231008\_142521 & 0.000 & 0.136 & 0.856 & 0.009 & 0.000 & 0.131 & 0.860 & 0.009 \\
\rowcolor{gray!14} GW231014\_040532 & 0.018 & 0.000 & 0.623 & 0.359 & 0.228 & 0.001 & 0.719 & 0.051 \\
\rowcolor{white} GW231026\_130704 & -- & -- & -- & -- & 0.000 & 0.063 & 0.921 & 0.016 \\
\rowcolor{gray!14} GW231029\_111508 & 0.000 & 0.000 & 0.945 & 0.055 & 0.000 & 0.001 & 0.966 & 0.034 \\
\rowcolor{white} GW231102\_071736 & 0.000 & 0.023 & 0.918 & 0.059 & 0.000 & 0.169 & 0.825 & 0.007 \\
\rowcolor{gray!14} GW231108\_125142 & -- & -- & -- & -- & 0.000 & 0.001 & 0.971 & 0.027 \\
\rowcolor{white} GW231110\_040320 & 0.080 & 0.000 & 0.676 & 0.244 & -- & -- & -- & -- \\
\rowcolor{gray!14} GW231113\_122623 & -- & -- & -- & -- & 0.000 & 0.000 & 0.895 & 0.104 \\
\rowcolor{white} GW231113\_150041 & -- & -- & -- & -- & 0.000 & 0.168 & 0.822 & 0.010 \\
\rowcolor{gray!14} GW231118\_071402 & 0.000 & 0.000 & 0.969 & 0.030 & 0.000 & 0.065 & 0.925 & 0.010 \\
\rowcolor{white} GW231119\_075248 & 0.000 & 0.145 & 0.846 & 0.008 & 0.000 & 0.197 & 0.797 & 0.006 \\
\rowcolor{gray!14} GW231127\_165300 & 0.000 & 0.083 & 0.907 & 0.011 & 0.000 & 0.137 & 0.853 & 0.009 \\
\rowcolor{white} GW231129\_081745 & 0.000 & 0.294 & 0.691 & 0.015 & 0.000 & 0.100 & 0.891 & 0.009 \\
\rowcolor{gray!14} GW231206\_233134 & 0.000 & 0.083 & 0.851 & 0.066 & 0.000 & 0.024 & 0.958 & 0.018 \\
\rowcolor{white} GW231206\_233901 & 0.000 & 0.091 & 0.898 & 0.011 & 0.000 & 0.120 & 0.871 & 0.009 \\
\rowcolor{gray!14} GW231213\_111417 & 0.000 & 0.073 & 0.919 & 0.008 & 0.000 & 0.166 & 0.827 & 0.007 \\
\rowcolor{white} GW231221\_135041 & -- & -- & -- & -- & 0.000 & 0.168 & 0.821 & 0.011 \\
\rowcolor{gray!14} GW231223\_032836 & 0.000 & 0.000 & 0.683 & 0.317 & 0.000 & 0.005 & 0.963 & 0.032 \\
\rowcolor{white} GW231226\_101520 & -- & -- & -- & -- & 0.000 & 0.002 & 0.977 & 0.021 \\
\rowcolor{gray!14} GW231230\_170116 & -- & -- & -- & -- & 0.000 & 0.002 & 0.957 & 0.041 \\
\rowcolor{white} GW231231\_154016 & -- & -- & -- & -- & 0.013 & 0.068 & 0.887 & 0.031 \\
\rowcolor{gray!14} GW240104\_164932 & -- & -- & -- & -- & 0.000 & 0.071 & 0.915 & 0.014 \\
\rowcolor{white} GW240107\_013215 & -- & -- & -- & -- & 0.000 & 0.000 & 0.886 & 0.114 \\
\rowcolor{gray!14} GW240109\_050431 & -- & -- & -- & -- & 0.001 & 0.015 & 0.967 & 0.018 \\
\rowcolor{white} GW240414\_054515 & -- & -- & -- & -- & 0.000 & 0.159 & 0.834 & 0.007 \\
\rowcolor{gray!14} GW240420\_175625 & -- & -- & -- & -- & 0.000 & 0.154 & 0.838 & 0.008 \\
\rowcolor{white} GW240426\_031451 & 0.000 & 0.096 & 0.874 & 0.029 & 0.000 & 0.163 & 0.830 & 0.007 \\
\rowcolor{gray!14} GW240501\_033534 & 0.000 & 0.162 & 0.830 & 0.007 & 0.000 & 0.132 & 0.861 & 0.008 \\
\rowcolor{white} GW240505\_133552 & 0.000 & 0.001 & 0.951 & 0.048 & 0.000 & 0.001 & 0.971 & 0.028 \\
\rowcolor{gray!14} GW240507\_041632 & 0.000 & 0.317 & 0.678 & 0.006 & -- & -- & -- & -- \\
\rowcolor{white} GW240511\_031507 & 0.000 & 0.364 & 0.622 & 0.013 & 0.000 & 0.301 & 0.693 & 0.006 \\
\rowcolor{gray!14} GW240513\_183302 & -- & -- & -- & -- & 0.013 & 0.020 & 0.899 & 0.068 \\
\rowcolor{white} GW240514\_121713 & 0.000 & 0.351 & 0.639 & 0.010 & 0.000 & 0.290 & 0.704 & 0.006 \\
\rowcolor{gray!14} GW240519\_012815 & 0.000 & 0.030 & 0.951 & 0.019 & 0.000 & 0.151 & 0.841 & 0.008 \\
\rowcolor{white} GW240525\_031210 & 0.000 & 0.000 & 0.670 & 0.330 & 0.000 & 0.025 & 0.957 & 0.017 \\
\rowcolor{gray!14} GW240527\_183429 & -- & -- & -- & -- & 0.000 & 0.000 & 0.913 & 0.087 \\
\rowcolor{white} GW240531\_040326 & -- & -- & -- & -- & 0.184 & 0.004 & 0.778 & 0.034 \\
\rowcolor{gray!14} GW240531\_075248 & 0.000 & 0.186 & 0.806 & 0.008 & 0.000 & 0.083 & 0.905 & 0.012 \\
\rowcolor{white} GW240601\_061200 & 0.000 & 0.071 & 0.918 & 0.012 & 0.000 & 0.013 & 0.967 & 0.021 \\
\rowcolor{gray!14} GW240612\_081540 & 0.000 & 0.009 & 0.955 & 0.035 & 0.000 & 0.140 & 0.851 & 0.009 \\
\rowcolor{white} GW240615\_113620 & 0.000 & 0.001 & 0.956 & 0.043 & 0.000 & 0.299 & 0.694 & 0.007 \\
\rowcolor{gray!14} GW240615\_160735 & -- & -- & -- & -- & 0.045 & 0.000 & 0.688 & 0.266 \\
\rowcolor{white} GW240618\_071627 & 0.000 & 0.053 & 0.832 & 0.116 & 0.000 & 0.158 & 0.833 & 0.009 \\
\rowcolor{gray!14} GW240621\_200935 & 0.000 & 0.051 & 0.915 & 0.033 & 0.000 & 0.052 & 0.936 & 0.012 \\
\rowcolor{white} GW240621\_214041 & 0.000 & 0.404 & 0.532 & 0.064 & 0.000 & 0.186 & 0.806 & 0.009 \\
\rowcolor{gray!14} GW240630\_101703 & -- & -- & -- & -- & 0.000 & 0.026 & 0.935 & 0.039 \\
\rowcolor{white} GW240703\_191355 & 0.000 & 0.180 & 0.810 & 0.010 & 0.000 & 0.281 & 0.712 & 0.007 \\
\rowcolor{gray!14} GW240705\_053215 & 0.000 & 0.138 & 0.847 & 0.015 & 0.000 & 0.051 & 0.933 & 0.016 \\
\rowcolor{white} GW240716\_034900 & -- & -- & -- & -- & 0.000 & 0.180 & 0.813 & 0.007 \\
\rowcolor{gray!14} GW240824\_205609 & 0.000 & 0.000 & 0.961 & 0.039 & 0.000 & 0.129 & 0.860 & 0.010 \\
\rowcolor{white} GW240902\_143306 & 0.000 & 0.394 & 0.478 & 0.128 & 0.000 & 0.018 & 0.946 & 0.036 \\
\rowcolor{gray!14} GW240907\_153833 & 0.000 & 0.095 & 0.896 & 0.009 & 0.000 & 0.178 & 0.816 & 0.006 \\
\rowcolor{white} GW240908\_082628 & 0.000 & 0.000 & 0.967 & 0.033 & 0.000 & 0.032 & 0.956 & 0.012 \\
\rowcolor{gray!14} GW240908\_125134 & 0.000 & 0.038 & 0.949 & 0.012 & 0.000 & 0.082 & 0.910 & 0.008 \\
\rowcolor{white} GW240919\_061559 & -- & -- & -- & -- & 0.000 & 0.027 & 0.962 & 0.011 \\
\rowcolor{gray!14} GW240920\_073424 & 0.000 & 0.124 & 0.774 & 0.102 & -- & -- & -- & -- \\
\rowcolor{white} GW240920\_124024 & 0.000 & 0.180 & 0.813 & 0.007 & 0.000 & 0.189 & 0.805 & 0.006 \\
\rowcolor{gray!14} GW240923\_204006 & 0.000 & 0.210 & 0.781 & 0.009 & 0.000 & 0.203 & 0.791 & 0.006 \\
\rowcolor{white} GW240924\_000316 & 0.000 & 0.001 & 0.903 & 0.095 & 0.000 & 0.099 & 0.893 & 0.008 \\
\rowcolor{gray!14} GW240930\_234614 & -- & -- & -- & -- & 0.000 & 0.080 & 0.908 & 0.012 \\
\rowcolor{white} GW241002\_030559 & 0.000 & 0.047 & 0.939 & 0.014 & 0.000 & 0.025 & 0.964 & 0.011 \\
\rowcolor{gray!14} GW241006\_015333 & -- & -- & -- & -- & 0.006 & 0.142 & 0.829 & 0.023 \\
\rowcolor{white} GW241007\_082943 & -- & -- & -- & -- & 0.000 & 0.105 & 0.876 & 0.019 \\
\rowcolor{gray!14} GW241009\_022835 & 0.000 & 0.006 & 0.913 & 0.082 & 0.000 & 0.126 & 0.865 & 0.009 \\
\rowcolor{white} GW241009\_084816 & 0.137 & 0.001 & 0.756 & 0.106 & -- & -- & -- & -- \\
\rowcolor{gray!14} GW241009\_220455 & 0.000 & 0.001 & 0.898 & 0.101 & 0.000 & 0.112 & 0.877 & 0.010 \\
\rowcolor{white} GW241101\_220523 & 0.000 & 0.001 & 0.954 & 0.045 & 0.007 & 0.004 & 0.961 & 0.028 \\
\rowcolor{gray!14} GW241102\_144729 & 0.000 & 0.017 & 0.967 & 0.017 & 0.000 & 0.100 & 0.892 & 0.008 \\
\rowcolor{white} GW241109\_033317 & 0.000 & 0.143 & 0.847 & 0.010 & 0.000 & 0.186 & 0.808 & 0.006 \\
\rowcolor{gray!14} GW241111\_111552 & -- & -- & -- & -- & 0.012 & 0.060 & 0.895 & 0.032 \\
\rowcolor{white} GW241114\_024711 & -- & -- & -- & -- & 0.000 & 0.114 & 0.870 & 0.016 \\
\rowcolor{gray!14} GW241116\_151753 & -- & -- & -- & -- & 0.000 & 0.063 & 0.919 & 0.017 \\
\rowcolor{white} GW241124\_024914 & -- & -- & -- & -- & 0.000 & 0.146 & 0.846 & 0.007 \\
\rowcolor{gray!14} GW241125\_010116 & 0.000 & 0.000 & 0.944 & 0.055 & 0.000 & 0.050 & 0.937 & 0.013 \\
\rowcolor{white} GW241129\_021832 & 0.000 & 0.000 & 0.670 & 0.330 & 0.001 & 0.001 & 0.965 & 0.034 \\
\rowcolor{gray!14} GW241130\_034908 & -- & -- & -- & -- & 0.000 & 0.219 & 0.772 & 0.009 \\
\rowcolor{white} GW241201\_055758 & -- & -- & -- & -- & 0.000 & 0.116 & 0.870 & 0.013 \\
\rowcolor{gray!14} GW241210\_060606 & 0.000 & 0.106 & 0.886 & 0.008 & 0.000 & 0.093 & 0.898 & 0.010 \\
\rowcolor{white} GW241210\_120900 & 0.000 & 0.212 & 0.774 & 0.014 & 0.000 & 0.053 & 0.937 & 0.010 \\
\rowcolor{gray!14} GW241229\_155844 & 0.000 & 0.047 & 0.940 & 0.013 & 0.000 & 0.114 & 0.877 & 0.009 \\
\rowcolor{white} GW241230\_084504 & 0.000 & 0.001 & 0.941 & 0.058 & 0.000 & 0.001 & 0.963 & 0.036 \\
\rowcolor{gray!14} GW241230\_233618 & 0.000 & 0.000 & 0.651 & 0.349 & 0.000 & 0.041 & 0.933 & 0.026 \\
\rowcolor{white} GW250101\_011205 & 0.000 & 0.072 & 0.914 & 0.013 & 0.000 & 0.043 & 0.943 & 0.013 \\
\rowcolor{gray!14} GW250104\_015122 & 0.000 & 0.000 & 0.941 & 0.059 & 0.000 & 0.152 & 0.840 & 0.008 \\
\rowcolor{white} GW250108\_152221 & 0.000 & 0.051 & 0.878 & 0.071 & 0.000 & 0.183 & 0.810 & 0.007 \\
\rowcolor{gray!14} GW250109\_010541 & -- & -- & -- & -- & 0.000 & 0.006 & 0.870 & 0.124 \\
\rowcolor{white} GW250109\_074552 & 0.000 & 0.056 & 0.933 & 0.011 & 0.000 & 0.167 & 0.827 & 0.007 \\
\rowcolor{gray!14} GW250116\_015318 & 0.000 & 0.000 & 0.918 & 0.082 & 0.000 & 0.054 & 0.933 & 0.013 \\
\rowcolor{white} GW250118\_023225 & 0.000 & 0.113 & 0.876 & 0.011 & 0.000 & 0.169 & 0.824 & 0.007 \\
\rowcolor{gray!14} GW250118\_170523 & 0.000 & 0.006 & 0.968 & 0.026 & 0.000 & 0.027 & 0.959 & 0.014 \\
\rowcolor{white} GW250119\_025138 & 0.000 & 0.051 & 0.933 & 0.016 & 0.000 & 0.167 & 0.826 & 0.007 \\
\hline
\rowcolor{gray!25} \multicolumn{9}{l}{\textbf{C4} (64 BHs)} \\*
\hline
\rowcolor{white} GW151226\_033853 & 0.033 & 0.000 & 0.000 & 0.967 & -- & -- & -- & -- \\
\rowcolor{gray!14} GW170729\_185629 & 0.000 & 0.000 & 0.000 & 1.000 & -- & -- & -- & -- \\
\rowcolor{white} GW190403\_051519 & 0.000 & 0.000 & 0.000 & 1.000 & -- & -- & -- & -- \\
\rowcolor{gray!14} GW190412\_053044 & 0.064 & 0.000 & 0.000 & 0.936 & -- & -- & -- & -- \\
\rowcolor{white} GW190426\_190642 & 0.000 & 0.000 & 0.001 & 0.999 & -- & -- & -- & -- \\
\rowcolor{gray!14} GW190517\_055101 & 0.000 & 0.000 & 0.000 & 1.000 & 0.002 & 0.000 & 0.437 & 0.561 \\
\rowcolor{white} GW190519\_153544 & 0.000 & 0.000 & 0.000 & 1.000 & 0.000 & 0.000 & 0.158 & 0.842 \\
\rowcolor{gray!14} GW190521\_030229 & 0.000 & 0.000 & 0.000 & 1.000 & -- & -- & -- & -- \\
\rowcolor{white} GW190620\_030421 & 0.000 & 0.000 & 0.000 & 1.000 & -- & -- & -- & -- \\
\rowcolor{gray!14} GW190706\_222641 & 0.000 & 0.000 & 0.000 & 1.000 & -- & -- & -- & -- \\
\rowcolor{white} GW190719\_215514 & 0.000 & 0.000 & 0.007 & 0.993 & -- & -- & -- & -- \\
\rowcolor{gray!14} GW190805\_211137 & 0.000 & 0.000 & 0.000 & 1.000 & -- & -- & -- & -- \\
\rowcolor{white} GW191109\_010717 & 0.000 & 0.000 & 0.000 & 1.000 & 0.000 & 0.008 & 0.001 & 0.991 \\
\rowcolor{gray!14} GW191127\_050227 & 0.000 & 0.000 & 0.000 & 1.000 & -- & -- & -- & -- \\
\rowcolor{white} GW200128\_022011 & 0.000 & 0.000 & 0.013 & 0.987 & -- & -- & -- & -- \\
\rowcolor{gray!14} GW200208\_222617 & 0.000 & 0.000 & 0.000 & 1.000 & -- & -- & -- & -- \\
\rowcolor{white} GW200220\_061928 & 0.000 & 0.001 & 0.399 & 0.600 & -- & -- & -- & -- \\
\rowcolor{gray!14} GW200225\_060421 & 0.000 & 0.000 & 0.000 & 1.000 & -- & -- & -- & -- \\
\rowcolor{white} GW200306\_093714 & 0.000 & 0.000 & 0.000 & 1.000 & -- & -- & -- & -- \\
\rowcolor{gray!14} GW200308\_173609 & 0.000 & 0.000 & 0.475 & 0.525 & -- & -- & -- & -- \\
\rowcolor{white} GW230630\_125806 & 0.000 & 0.000 & 0.282 & 0.718 & -- & -- & -- & -- \\
\rowcolor{gray!14} GW230704\_212616 & 0.000 & 0.000 & 0.000 & 1.000 & -- & -- & -- & -- \\
\rowcolor{white} GW230712\_090405 & 0.000 & 0.433 & 0.000 & 0.567 & -- & -- & -- & -- \\
\rowcolor{gray!14} GW230819\_171910 & 0.000 & 0.131 & 0.240 & 0.629 & -- & -- & -- & -- \\
\rowcolor{white} GW230820\_212515 & 0.000 & 0.000 & 0.451 & 0.549 & -- & -- & -- & -- \\
\rowcolor{gray!14} GW230825\_041334 & 0.000 & 0.000 & 0.000 & 1.000 & -- & -- & -- & -- \\
\rowcolor{white} GW230922\_040658 & 0.000 & 0.000 & 0.000 & 1.000 & -- & -- & -- & -- \\
\rowcolor{gray!14} GW230928\_215827 & 0.000 & 0.000 & 0.000 & 1.000 & -- & -- & -- & -- \\
\rowcolor{white} GW231028\_153006 & 0.000 & 0.000 & 0.000 & 1.000 & 0.000 & 0.000 & 0.500 & 0.500 \\
\rowcolor{gray!14} GW231113\_122623 & 0.000 & 0.000 & 0.000 & 1.000 & -- & -- & -- & -- \\
\rowcolor{white} GW231113\_150041 & 0.000 & 0.042 & 0.000 & 0.958 & -- & -- & -- & -- \\
\rowcolor{gray!14} GW231118\_005626 & 0.000 & 0.000 & 0.000 & 1.000 & -- & -- & -- & -- \\
\rowcolor{white} GW231123\_135430 & 0.000 & 0.000 & 0.000 & 1.000 & 0.000 & 0.000 & 0.000 & 1.000 \\
\rowcolor{gray!14} GW231230\_170116 & 0.000 & 0.000 & 0.233 & 0.767 & -- & -- & -- & -- \\
\rowcolor{white} GW240104\_164932 & 0.000 & 0.126 & 0.134 & 0.740 & -- & -- & -- & -- \\
\rowcolor{gray!14} GW240107\_013215 & 0.000 & 0.000 & 0.000 & 1.000 & -- & -- & -- & -- \\
\rowcolor{white} GW240513\_183302 & 0.000 & 0.000 & 0.000 & 1.000 & -- & -- & -- & -- \\
\rowcolor{gray!14} GW240515\_005301 & 0.000 & 0.000 & 0.000 & 1.000 & 0.160 & 0.000 & 0.313 & 0.527 \\
\rowcolor{white} GW240526\_093944 & 0.077 & 0.000 & 0.000 & 0.923 & -- & -- & -- & -- \\
\rowcolor{gray!14} GW240527\_183429 & 0.000 & 0.000 & 0.000 & 1.000 & -- & -- & -- & -- \\
\rowcolor{white} GW240531\_040326 & 0.020 & 0.000 & 0.039 & 0.941 & -- & -- & -- & -- \\
\rowcolor{gray!14} GW240615\_160735 & 0.000 & 0.000 & 0.011 & 0.989 & -- & -- & -- & -- \\
\rowcolor{white} GW240622\_004008 & 0.001 & 0.000 & 0.000 & 0.999 & -- & -- & -- & -- \\
\rowcolor{gray!14} GW240630\_101703 & 0.000 & 0.343 & 0.000 & 0.657 & -- & -- & -- & -- \\
\rowcolor{white} GW240920\_073424 & -- & -- & -- & -- & 0.000 & 0.000 & 0.000 & 0.999 \\
\rowcolor{gray!14} GW241007\_082943 & 0.000 & 0.003 & 0.078 & 0.919 & -- & -- & -- & -- \\
\rowcolor{white} GW241011\_233834 & 0.000 & 0.000 & 0.000 & 1.000 & -- & -- & -- & -- \\
\rowcolor{gray!14} GW241110\_124123 & 0.000 & 0.000 & 0.000 & 1.000 & -- & -- & -- & -- \\
\rowcolor{white} GW241113\_163507 & 0.000 & 0.000 & 0.000 & 1.000 & 0.182 & 0.000 & 0.005 & 0.813 \\
\rowcolor{gray!14} GW241114\_024711 & 0.000 & 0.000 & 0.000 & 1.000 & -- & -- & -- & -- \\
\rowcolor{white} GW241116\_151753 & 0.000 & 0.000 & 0.000 & 1.000 & -- & -- & -- & -- \\
\rowcolor{gray!14} GW241127\_061008 & 0.000 & 0.000 & 0.000 & 1.000 & 0.000 & 0.000 & 0.368 & 0.631 \\
\rowcolor{white} GW241201\_055758 & 0.000 & 0.000 & 0.271 & 0.729 & -- & -- & -- & -- \\
\rowcolor{gray!14} GW241225\_082815 & 0.000 & 0.000 & 0.000 & 1.000 & 0.000 & 0.000 & 0.000 & 1.000 \\
\rowcolor{white} GW250109\_010541 & 0.000 & 0.045 & 0.002 & 0.954 & -- & -- & -- & -- \\
\end{longtable*}
}

\bibliographystyle{apsrev4-2}
\bibliography{refs}

@article{Mandel:2018hfr,
    author = "Mandel, Ilya and Farmer, Alison",
    title = "{Merging stellar-mass binary black holes}",
    eprint = "1806.05820",
    archivePrefix = "arXiv",
    primaryClass = "astro-ph.HE",
    doi = "10.1016/j.physrep.2022.01.003",
    journal = "Phys. Rept.",
    volume = "955",
    pages = "1--24",
    year = "2022"
}

@article{Gerosa:2021mno,
    author = "Gerosa, Davide and Fishbach, Maya",
    title = "{Hierarchical mergers of stellar-mass black holes and their gravitational-wave signatures}",
    eprint = "2105.03439",
    archivePrefix = "arXiv",
    primaryClass = "astro-ph.HE",
    doi = "10.1038/s41550-021-01398-w",
    journal = "Nature Astron.",
    volume = "5",
    number = "8",
    pages = "749--760",
    year = "2021"
}

@article{Mandel:2015qlu,
    author = "Mandel, Ilya and de Mink, Selma E.",
    title = "{Merging binary black holes formed through chemically homogeneous evolution in short-period stellar binaries}",
    eprint = "1601.00007",
    archivePrefix = "arXiv",
    primaryClass = "astro-ph.HE",
    doi = "10.1093/mnras/stw379",
    journal = "Mon. Not. Roy. Astron. Soc.",
    volume = "458",
    number = "3",
    pages = "2634--2647",
    year = "2016"
}

@article{Marchant:2016wow,
    author = "Marchant, Pablo and Langer, Norbert and Podsiadlowski, Philipp and Tauris, Thomas M. and Moriya, Takashi J.",
    title = "{A new route towards merging massive black holes}",
    eprint = "1601.03718",
    archivePrefix = "arXiv",
    primaryClass = "astro-ph.SR",
    doi = "10.1051/0004-6361/201628133",
    journal = "Astron. Astrophys.",
    volume = "588",
    pages = "A50",
    year = "2016"
}

@article{deMink:2016vkw,
    author = "de Mink, S. E. and Mandel, I.",
    title = "{The chemically homogeneous evolutionary channel for binary black hole mergers: rates and properties of gravitational-wave events detectable by advanced LIGO}",
    eprint = "1603.02291",
    archivePrefix = "arXiv",
    primaryClass = "astro-ph.HE",
    doi = "10.1093/mnras/stw1219",
    journal = "Mon. Not. Roy. Astron. Soc.",
    volume = "460",
    number = "4",
    pages = "3545--3553",
    year = "2016"
}

@article{Stone:2016wzz,
    author = "Stone, Nicholas C. and Metzger, Brian D. and Haiman, Zolt{\'a}n",
    title = "{Assisted inspirals of stellar mass black holes embedded in AGN discs: solving the {\textquoteleft}final au problem{\textquoteright}}",
    eprint = "1602.04226",
    archivePrefix = "arXiv",
    primaryClass = "astro-ph.GA",
    doi = "10.1093/mnras/stw2260",
    journal = "Mon. Not. Roy. Astron. Soc.",
    volume = "464",
    number = "1",
    pages = "946--954",
    year = "2017"
}

@article{Rodriguez:2019huv,
    author = "Rodriguez, Carl L. and Zevin, Michael and Amaro-Seoane, Pau and Chatterjee, Sourav and Kremer, Kyle and Rasio, Frederic A. and Ye, Claire S.",
    title = "{Black holes: The next generation{\textemdash}repeated mergers in dense star clusters and their gravitational-wave properties}",
    eprint = "1906.10260",
    archivePrefix = "arXiv",
    primaryClass = "astro-ph.HE",
    doi = "10.1103/PhysRevD.100.043027",
    journal = "Phys. Rev. D",
    volume = "100",
    number = "4",
    pages = "043027",
    year = "2019"
}

@article{Baibhav:2020xdf,
    author = "Baibhav, Vishal and Gerosa, Davide and Berti, Emanuele and Wong, Kaze W. K. and Helfer, Thomas and Mould, Matthew",
    title = "{The mass gap, the spin gap, and the origin of merging binary black holes}",
    eprint = "2004.00650",
    archivePrefix = "arXiv",
    primaryClass = "astro-ph.HE",
    doi = "10.1103/PhysRevD.102.043002",
    journal = "Phys. Rev. D",
    volume = "102",
    number = "4",
    pages = "043002",
    year = "2020"
}

@article{Buonanno:2007sv,
    author = "Buonanno, Alessandra and Kidder, Lawrence E. and Lehner, Luis",
    title = "{Estimating the final spin of a binary black hole coalescence}",
    eprint = "0709.3839",
    archivePrefix = "arXiv",
    primaryClass = "astro-ph",
    doi = "10.1103/PhysRevD.77.026004",
    journal = "Phys. Rev. D",
    volume = "77",
    pages = "026004",
    year = "2008"
}

@article{Hofmann:2016yih,
    author = "Hofmann, Fabian and Barausse, Enrico and Rezzolla, Luciano",
    title = "{The final spin from binary black holes in quasi-circular orbits}",
    eprint = "1605.01938",
    archivePrefix = "arXiv",
    primaryClass = "gr-qc",
    doi = "10.3847/2041-8205/825/2/L19",
    journal = "Astrophys. J. Lett.",
    volume = "825",
    number = "2",
    pages = "L19",
    year = "2016"
}

@article{LIGOScientific:2025pvj,
    author = "Abac, A. G. and others",
    collaboration = "LIGO Scientific, Virgo, KAGRA",
    title = "{GWTC-4.0: Population Properties of Merging Compact Binaries}",
    eprint = "2508.18083",
    archivePrefix = "arXiv",
    primaryClass = "astro-ph.HE",
    reportNumber = "LIGO-P2400004",
    doi = "10.3847/2041-8213/ae771e",
    journal = "Astrophys. J. Lett.",
    volume = "1005",
    number = "2",
    pages = "L51",
    year = "2026"
}

@article{LIGOScientific:2026ctl,
    author = "Abac, A. G. and others",
    collaboration = "LIGO Scientific, VIRGO, KAGRA",
    title = "{GWTC-5.0: Population Properties of Merging Compact Binaries}",
    journal = "arXiv e-prints",
    eprint = "2605.27226",
    archivePrefix = "arXiv",
    primaryClass = "astro-ph.HE",
    reportNumber = "LIGO-P2600045",
    month = "5",
    year = "2026"
}

@article{LIGOScientific:2026wfs,
    author = "Abac, A. G. and others",
    collaboration = "LIGO Scientific, VIRGO, KAGRA",
    title = "{GWTC-5.0: Observations from the Second Part of the Fourth LIGO-Virgo-KAGRA Observing Run and Updates to the Gravitational-Wave Transient Catalog}",
    journal = "arXiv e-prints",
    eprint = "2605.27225",
    archivePrefix = "arXiv",
    primaryClass = "gr-qc",
    reportNumber = "LIGO-P2600152",
    month = "5",
    year = "2026"
}

@article{LIGOScientific:2025slb,
    author = "Abac, A. G. and others",
    collaboration = "LIGO Scientific, VIRGO, KAGRA",
    title = "{GWTC-4.0: Updating the Gravitational-Wave Transient Catalog with Observations from the First Part of the Fourth LIGO-Virgo-KAGRA Observing Run}",
    eprint = "2508.18082",
    archivePrefix = "arXiv",
    primaryClass = "gr-qc",
    reportNumber = "LIGO-P2400386",
    doi = "10.3847/2041-8213/ae2c74",
    journal = "Astrophys. J. Lett.",
    volume = "1004",
    number = "2",
    pages = "L22",
    year = "2026"
}

@article{KAGRA:2021vkt,
    author = "Abbott, R. and others",
    collaboration = "KAGRA, VIRGO, LIGO Scientific",
    title = "{GWTC-3: Compact Binary Coalescences Observed by LIGO and Virgo during the Second Part of the Third Observing Run}",
    eprint = "2111.03606",
    archivePrefix = "arXiv",
    primaryClass = "gr-qc",
    reportNumber = "LIGO-P2000318",
    doi = "10.1103/PhysRevX.13.041039",
    journal = "Phys. Rev. X",
    volume = "13",
    number = "4",
    pages = "041039",
    year = "2023"
}

@article{LIGOScientific:2020ibl,
    author = "Abbott, R. and others",
    collaboration = "LIGO Scientific, Virgo",
    title = "{GWTC-2: Compact Binary Coalescences Observed by LIGO and Virgo During the First Half of the Third Observing Run}",
    eprint = "2010.14527",
    archivePrefix = "arXiv",
    primaryClass = "gr-qc",
    reportNumber = "P2000061",
    doi = "10.1103/PhysRevX.11.021053",
    journal = "Phys. Rev. X",
    volume = "11",
    pages = "021053",
    year = "2021"
}

@article{LIGOScientific:2018mvr,
    author = "Abbott, B. P. and others",
    collaboration = "LIGO Scientific, Virgo",
    title = "{GWTC-1: A Gravitational-Wave Transient Catalog of Compact Binary Mergers Observed by LIGO and Virgo during the First and Second Observing Runs}",
    eprint = "1811.12907",
    archivePrefix = "arXiv",
    primaryClass = "astro-ph.HE",
    reportNumber = "LIGO-P1800307",
    doi = "10.1103/PhysRevX.9.031040",
    journal = "Phys. Rev. X",
    volume = "9",
    number = "3",
    pages = "031040",
    year = "2019"
}

@article{Ray:2026uur,
    author = "Ray, Anarya and Mukherjee, Shirsha and Zevin, Michael and Kalogera, Vicky",
    title = "{On the Astrophysical Origin of Binary Black Hole Subpopulations: A Tale of Three Channels?}",
    eprint = "2603.17987",
    archivePrefix = "arXiv",
    primaryClass = "astro-ph.HE",
    reportNumber = "LIGO-P2600074",
    doi = "10.3847/2041-8213/ae80cb",
    journal = "Astrophys. J. Lett.",
    volume = "1005",
    number = "2",
    pages = "L55",
    year = "2026"
}

@article{Flanagan:2026btu,
    author = "Flanagan, Elizabeth and Stegmann, Jakob and Romero-Shaw, Isobel and Callister, Thomas and Olejak, Aleksandra and Antonini, Fabio",
    title = "{Distinct Spin Properties and Astrophysical Origin of Low-mass Binary Black Holes in Gravitational-wave Data}",
    eprint = "2607.00565",
    archivePrefix = "arXiv",
    primaryClass = "astro-ph.HE",
    doi = "10.3847/2041-8213/aec869",
    journal = "Astrophys. J. Lett.",
    volume = "1013",
    number = "2",
    pages = "L52",
    year = "2026"
}

@article{Plunkett:2026pxt,
    author = "Plunkett, Cailin and Vitale, Salvatore and Callister, Thomas and Zevin, Michael",
    collaboration = "SPINS",
    title = "{Signatures of a Subpopulation of Hierarchical Mergers in the GWTC-4 Gravitational-Wave Dataset}",
    eprint = "2601.07908",
    archivePrefix = "arXiv",
    primaryClass = "gr-qc",
    doi = "10.1103/n6p4-ftgq",
    journal = "Phys. Rev. Lett.",
    volume = "137",
    number = "2",
    pages = "021404",
    year = "2026"
}

@article{Wolfe:2026meb,
    author = "Wolfe, Noah E. and Vitale, Salvatore and Zevin, Michael",
    title = "{No model-independent evidence for a peak in binary black hole spin (mis)alignments}",
    journal = "Astrophys. J. Lett.",
    volume = "1007",
    number = "2",
    pages = "L45",
    year = "2026",
    doi = "10.3847/2041-8213/ae90ae",
    eprint = "2605.05300",
    archivePrefix = "arXiv",
    primaryClass = "astro-ph.HE"
}

@article{Olejak:2024qxr,
    author = "Olejak, Aleksandra and Klencki, Jakub and Xu, Xiao-Tian and Wang, Chen and Belczynski, Krzysztof and Lasota, Jean-Pierre",
    title = "{Unequal-mass, highly-spinning binary black hole mergers in the stable mass transfer formation channel}",
    eprint = "2404.12426",
    archivePrefix = "arXiv",
    primaryClass = "astro-ph.HE",
    doi = "10.1051/0004-6361/202450480",
    journal = "Astron. Astrophys.",
    volume = "689",
    pages = "A305",
    year = "2024"
}

@article{LIGOScientific:2021usb,
    author = "Abbott, R. and others",
    collaboration = "LIGO Scientific, VIRGO",
    title = "{GWTC-2.1: Deep extended catalog of compact binary coalescences observed by LIGO and Virgo during the first half of the third observing run}",
    eprint = "2108.01045",
    archivePrefix = "arXiv",
    primaryClass = "gr-qc",
    reportNumber = "LIGO-P2100063",
    doi = "10.1103/PhysRevD.109.022001",
    journal = "Phys. Rev. D",
    volume = "109",
    number = "2",
    pages = "022001",
    year = "2024"
}

@book{bishop2006pattern,
  title={Pattern Recognition and Machine Learning},
  author={Bishop, Christopher M.},
  year={2006},
  publisher={Springer},
  address={New York},
  isbn={978-0-387-31073-2}
}

@article{Pedregosa:2011ork,
    author = "Pedregosa, Fabian and others",
    title = "{Scikit-learn: Machine Learning in Python}",
    eprint = "1201.0490",
    archivePrefix = "arXiv",
    primaryClass = "cs.LG",
    journal = "J. Machine Learning Res.",
    volume = "12",
    pages = "2825--2830",
    year = "2011"
}

@article{SmokingGun:2026,
    author = "Li, Yin-Jie and Wang, Yuan-Zhu and Tang, Shao-Peng and Fan, Yi-Zhong",
    title = "{Smoking-gun evidence for hierarchical black-hole mergers}",
    journal = "arXiv e-prints",
    eprint = "2607.01121",
    archivePrefix = "arXiv",
    primaryClass = "astro-ph.HE",
    month = "7",
    year = "2026"
}

@article{BinnedGP:2026,
    author = "Sridhar, Omkar and Ray, Anarya and Kalogera, Vicky",
    title = "{Characterizing Binary Black Hole Subpopulations in GWTC-4 with Binned Gaussian Processes: On the Origins of the $35\,M_{\odot}$ Peak}",
    eprint = "2511.22093",
    archivePrefix = "arXiv",
    primaryClass = "astro-ph.HE",
    reportNumber = "LIGO-P2500712",
    doi = "10.3847/2041-8213/ae8011",
    journal = "Astrophys. J. Lett.",
    volume = "1005",
    number = "2",
    pages = "L54",
    year = "2026"
}

@article{ModelAgnostic4D:2026,
    author = "Ray, Anarya and Kalogera, Vicky",
    title = "{A Four-dimensional Model-agnostic Probe into the Astrophysical Origins of Binary Black Hole Subpopulations}",
    journal = "arXiv e-prints",
    eprint = "2607.28622",
    archivePrefix = "arXiv",
    primaryClass = "astro-ph.HE",
    month = "7",
    year = "2026"
}

@article{MultiMix:2026,
    author = "Zeeshan, Muhammad and O'Shaughnessy, Richard",
    title = "{Uncovering Hierarchical Sub-Population of Binary Black Holes}",
    journal = "arXiv e-prints",
    eprint = "2607.15431",
    archivePrefix = "arXiv",
    primaryClass = "astro-ph.HE",
    month = "7",
    year = "2026"
}

@article{AGNHier:2026,
    author = "Li, Yin-Jie and Wang, Yuan-Zhu and Tang, Shao-Peng and Fan, Yi-Zhong",
    title = "{Aligned Hierarchical Black Hole Mergers in Active-Galactic-Nuclei Disks Revealed by GWTC-4}",
    eprint = "2509.23897",
    archivePrefix = "arXiv",
    primaryClass = "astro-ph.HE",
    doi = "10.1103/qyfv-wkv1",
    journal = "Phys. Rev. Lett.",
    volume = "137",
    number = "2",
    pages = "021407",
    year = "2026"
}

@article{PriorDegTilt:2026,
    author = "Wolfe, Noah E. and Hussain, Asad and Heinzel, Jack and Vitale, Salvatore",
    title = "{Binary-black hole spin population results may be driven by prior degeneracies}",
    journal = "arXiv e-prints",
    eprint = "2609.10753",
    archivePrefix = "arXiv",
    primaryClass = "gr-qc",
    month = "9",
    year = "2026"
}

@article{SpinStruct:2026,
    author = {{\'A}lvarez-L{\'o}pez, Sof{\'i}a and Heinzel, Jack and Vitale, Salvatore},
    title = "{Evidence for additional structure in the effective spin distribution hints at multiple formation pathways in GWTC-5.0}",
    journal = "arXiv e-prints",
    eprint = "2606.12205",
    archivePrefix = "arXiv",
    primaryClass = "astro-ph.HE",
    month = "6",
    year = "2026"
}

@article{AccretionSpin:2026,
    author = "Roupas, Zacharias",
    title = "{Evidence for an accretion-driven subpopulation of black holes in GWTC-5.0}",
    journal = "arXiv e-prints",
    eprint = "2608.29072",
    archivePrefix = "arXiv",
    primaryClass = "astro-ph.HE",
    month = "8",
    year = "2026"
}

@article{UMAPBH:2026,
    author = "A. J. Amsellem and Maga{\~n}a Hernandez, I. and A. Palmese and J. Gassert",
    title = "{Data-Driven Trends and Subpopulations in the Gravitational Wave Binary Black Hole Merger Population with UMAP}",
    journal = "arXiv e-prints",
    eprint = "2603.06566",
    archivePrefix = "arXiv",
    primaryClass = "astro-ph.HE",
    month = "3",
    year = "2026"
}

@article{BimodalBH:2026,
    author = "R. Willcox and F. R. N. Schneider and E. Laplace and P. Podsiadlowski and K. Maltsev and I. Mandel and P. Marchant and H. Sana and T. G. F. Li and T. Hertog",
    title = "{Good things always come in 3s: Trimodality in the binary black-hole chirp-mass distribution supports bimodal black-hole formation}",
    journal = "Astron. Astrophys.",
    volume = "714",
    pages = "A314",
    year = "2026",
    doi = "10.1051/0004-6361/202557611",
    eprint = "2510.07573",
    archivePrefix = "arXiv",
    primaryClass = "astro-ph.SR"
}

@article{CompactPeaks:2026,
    author = "Shanika Galaudage",
    title = "{Compactness Peaks and Subpopulations: Probing Stellar Physics and Formation Channels of Merging Binary Black Holes}",
    journal = "arXiv e-prints",
    eprint = "2605.25994",
    archivePrefix = "arXiv",
    primaryClass = "astro-ph.HE",
    month = "5",
    year = "2026"
}

@article{MassDepSpin:2026,
    author = "Asad Hussain and Maximiliano Isi and Aaron Zimmerman",
    title = "{Evidence for mass-dependent spin subpopulations in GWTC-4}",
    journal = "arXiv e-prints",
    eprint = "2605.24281",
    archivePrefix = "arXiv",
    primaryClass = "astro-ph.HE",
    month = "5",
    year = "2026"
}

@article{AGNFracCross:2026,
    author = "Lucas Pouw and Lorenzo Speri and Niccol\`o Veronesi and Elena Maria Rossi",
    title = "{Unifying spatial correlation with hierarchical population inference to constrain the AGN channel for binary black hole mergers}",
    journal = "arXiv e-prints",
    eprint = "2609.17665",
    archivePrefix = "arXiv",
    primaryClass = "astro-ph.HE",
    month = "9",
    year = "2026"
}

@article{KickRetention:2026,
    author = "Tousif Islam",
    title = "{Recoil kicks from binary black hole mergers in GWTC catalogs: implications for retention and hierarchical mergers}",
    journal = "arXiv e-prints",
    eprint = "2604.04546",
    archivePrefix = "arXiv",
    primaryClass = "astro-ph.HE",
    month = "4",
    year = "2026"
}

@article{ClusterRetain:2026,
    author = "Debatri Chattopadhyay and Mar{\'i}n Pina, Daniel and Mark Gieles and Fabio Antonini and Fronimos Pouliasis, Fotios",
    title = "{Repopulating the pair-instability mass gap without sustained growth to massive IMBHs: the case of 47\,Tuc}",
    journal = "arXiv e-prints",
    eprint = "2604.09773",
    archivePrefix = "arXiv",
    primaryClass = "astro-ph.HE",
    month = "4",
    year = "2026"
}

@article{AGNTrap:2026,
    author = "Gonglewski, Katherine L. and Secunda, Amy and Mac Low, Mordecai-Mark and Ford, K. E. Saavik and McKernan, Barry and Schneider, Fabian R. N.",
    title = "{Orbital Migration of Interacting Stellar Mass Black Holes in Disks around Supermassive Black Holes. III. Mass Distribution of Hierarchical Mergers}",
    eprint = "2608.13641",
    archivePrefix = "arXiv",
    primaryClass = "astro-ph.GA",
    doi = "10.3847/1538-4357/ae9eaf",
    journal = "Astrophys. J.",
    volume = "1011",
    number = "1",
    pages = "107",
    year = "2026"
}

@article{SpinPriorVolume:2026,
    author = "Vaishak Prasad and B. S. Sathyaprakash",
    title = "{Are black hole spins truly near-zero?}",
    journal = "arXiv e-prints",
    eprint = "2602.12859",
    archivePrefix = "arXiv",
    primaryClass = "gr-qc",
    month = "2",
    year = "2026"
}

@article{MidThirties:2025,
    author = "Roy, Soumendra Kishore and van Son, Lieke A. C. and Farr, Will M.",
    title = "{A Mid-Thirties Crisis: Dissecting the Properties of
        Gravitational Wave Sources Near the 35 Solar Mass Peak}",
    journal = "Class. Quant. Grav.",
    eprint = "2507.01086",
    archivePrefix = "arXiv",
    primaryClass = "astro-ph.HE",
    doi = "10.1088/1361-6382/ae1921",
    volume = "42",
    number = "22",
    pages = "225008",
    year = "2025"
}

@article{SpinPlateau:2021,
    author = "Tagawa, Hiromichi and Haiman, Zolt{\'a}n and Bartos, Imre and Kocsis, Bence and Omukai, Kazuyuki",
    title = "{Signatures of Hierarchical Mergers in Black Hole Spin and Mass
        distribution}",
    journal = "Mon. Not. Roy. Astron. Soc.",
    eprint = "2104.09510",
    archivePrefix = "arXiv",
    primaryClass = "astro-ph.HE",
    doi = "10.1093/mnras/stab2315",
    volume = "507",
    number = "3",
    pages = "3362--3380",
    year = "2021"
}

@article{Catastrophe:2022,
    author = "Zevin, Michael and Holz, Daniel E.",
    title = "{Avoiding a Cluster Catastrophe: Retention Efficiency and the
        Binary Black Hole Mass Spectrum}",
    journal = "Astrophys. J. Lett.",
    eprint = "2205.08549",
    archivePrefix = "arXiv",
    primaryClass = "astro-ph.HE",
    doi = "10.3847/2041-8213/ac853d",
    volume = "935",
    pages = "L20",
    year = "2022"
}

@article{Yates:2023cv,
  author = {Yates, Luke A. and Aandahl, Zach and Richards, Shane A. and Brook, Barry W.},
  title  = {{Cross validation for model selection: A review with examples from ecology}},
  journal = {Ecological Monographs}, volume = {93}, number = {1}, pages = {e1557}, year = {2023},
  doi = {10.1002/ecm.1557}, eprint = {2203.04552}, archivePrefix = {arXiv},
}

@article{Yates:2021mse,
  author = {Yates, Luke A. and Richards, Shane A. and Brook, Barry W.},
  title  = {{Parsimonious model selection using information theory: a modified selection rule}},
  journal = {Ecology}, volume = {102}, number = {10}, pages = {e03475}, year = {2021},
  doi = {10.1002/ecy.3475},
}

@article{Kuhn:1955,
    author = "Kuhn, Harold W.",
    title = "{The Hungarian Method for the Assignment Problem}",
    journal = "Nav. Res. Logist. Q.",
    volume = "2",
    number = "1--2",
    pages = "83--97",
    year = "1955",
    doi = "10.1002/nav.3800020109"
}

@article{Jaccard:1912,
    author = "Jaccard, Paul",
    title = "{The Distribution of the Flora in the Alpine Zone}",
    journal = "New Phytol.",
    volume = "11",
    number = "2",
    pages = "37--50",
    year = "1912",
    doi = "10.1111/j.1469-8137.1912.tb05611.x"
}

@article{GMMClust:2019,
    author = "Powell, Jade and Stevenson, Simon and Mandel, Ilya and Ti{\v n}o, Peter",
    title = "{Unmodelled Clustering Methods for Gravitational Wave Populations of Compact Binary Mergers}",
    journal = "Mon. Not. R. Astron. Soc.",
    volume = "488",
    pages = "3810--3817",
    year = "2019",
    doi = "10.1093/mnras/stz1938",
    eprint = "1905.04825",
    archivePrefix = "arXiv",
    primaryClass = "astro-ph.HE"
}

@article{Banagiri:2025,
    author = "Banagiri, Sharan and Thrane, Eric and Lasky, Paul D.",
    title = "{Evidence for Three Subpopulations of Merging Binary Black Holes at Different Primary Masses}",
    journal = "Phys. Rev. Lett.",
    volume = "137",
    pages = "021403",
    year = "2026",
    doi = "10.1103/blyb-lqv6",
    eprint = "2509.15646",
    archivePrefix = "arXiv",
    primaryClass = "astro-ph.HE"
}

@article{Guttman:2026,
    author = "Guttman, Nir and Lasky, Paul D. and Thrane, Eric",
    title = "{Evidence for four black hole merger subpopulations in the fifth gravitational wave catalog}",
    journal = "arXiv e-prints",
    eprint = "2607.22011",
    archivePrefix = "arXiv",
    primaryClass = "astro-ph.HE",
    month = "7",
    year = "2026"
}

@article{RJMCMCSub:2026,
    author = "Cheng, April Qiu and Toubiana, Alexandre and Biscoveanu, Sylvia and Gair, Jonathan",
    title = "{Reversible-jump MCMC reveals binary black hole subpopulations with distinct redshift evolution}",
    journal = "arXiv e-prints",
    eprint = "2605.25980",
    archivePrefix = "arXiv",
    primaryClass = "astro-ph.HE",
    month = "5",
    year = "2026"
}

@article{ThreeSpinPop:2026,
    author = "Hussain, Asad and Isi, Maximiliano and Zimmerman, Aaron",
    title = "{Three subpopulations of binary black holes in mass, spin magnitudes and tilts following GWTC-5}",
    journal = "arXiv e-prints",
    eprint = "2610.32935",
    archivePrefix = "arXiv",
    primaryClass = "astro-ph.HE",
    month = "10",
    year = "2026"
}

@article{Ng:2018gqa,
    author = "Ng, Ken K. Y. and Vitale, Salvatore and Zimmerman, Aaron and Chatziioannou, Katerina and Gerosa, Davide and Haster, Carl-Johan",
    title = "{Gravitational-wave astrophysics with effective-spin measurements: Asymmetries and selection biases}",
    eprint = "1805.03046",
    archivePrefix = "arXiv",
    primaryClass = "gr-qc",
    doi = "10.1103/PhysRevD.98.083007",
    journal = "Phys. Rev. D",
    volume = "98",
    number = "8",
    pages = "083007",
    year = "2018"
}

@article{Mandel:2018mve,
    author = "Mandel, Ilya and Farr, Will M. and Gair, Jonathan R.",
    title = "{Extracting distribution parameters from multiple uncertain observations with selection biases}",
    eprint = "1809.02063",
    archivePrefix = "arXiv",
    primaryClass = "physics.data-an",
    doi = "10.1093/mnras/stz896",
    journal = "Mon. Not. R. Astron. Soc.",
    volume = "486",
    number = "1",
    pages = "1086--1093",
    year = "2019"
}

@article{Sadiq:2022mwm,
    author = "Sadiq, Jam and Dent, Thomas and Wysocki, Daniel",
    title = "{Flexible and fast estimation of binary merger population distributions with an adaptive kernel density estimator}",
    eprint = "2112.12659",
    archivePrefix = "arXiv",
    primaryClass = "gr-qc",
    doi = "10.1103/PhysRevD.105.123014",
    journal = "Phys. Rev. D",
    volume = "105",
    number = "12",
    pages = "123014",
    year = "2022"
}

@article{Antonini:2024het,
    author = "Antonini, Fabio and Romero-Shaw, Isobel M. and Callister, Thomas",
    title = "{Star Cluster Population of High Mass Black Hole Mergers in Gravitational Wave Data}",
    eprint = "2406.19044",
    archivePrefix = "arXiv",
    primaryClass = "astro-ph.HE",
    doi = "10.1103/PhysRevLett.134.011401",
    journal = "Phys. Rev. Lett.",
    volume = "134",
    number = "1",
    pages = "011401",
    year = "2025"
}

@article{TwoPopSpin:2024,
    author = "Li, Yin-Jie and Wang, Yuan-Zhu and Tang, Shao-Peng and Fan, Yi-Zhong",
    title = "{Resolving the Stellar-Collapse and Hierarchical-Merger origins of the Coalescing Black Holes}",
    journal = "Phys. Rev. Lett.",
    eprint = "2303.02973",
    archivePrefix = "arXiv",
    primaryClass = "astro-ph.HE",
    doi = "10.1103/PhysRevLett.133.051401",
    volume = "133",
    pages = "051401",
    year = "2024"
}

@article{SpinReview:2026,
    author = "Biscoveanu, Sylvia",
    title = "{The First Decade of Gravitational-Wave Measurements of Black Hole Spins}",
    eprint = "2606.06209",
    archivePrefix = "arXiv",
    primaryClass = "gr-qc",
    reportNumber = "LIGO-P2600283",
    doi = "10.3390/galaxies14040077",
    journal = "Galaxies",
    volume = "14",
    number = "4",
    pages = "77",
    year = "2026"
}

@article{SpinPriorImpact:2026,
    author = "Kobayashi, Kazuya and Iwaya, Masaki and Morisaki, Soichiro and Hotokezaka, Kenta and Kinugawa, Tomoya",
    title = "{Impact of spin priors on the population inference of merging binary black holes}",
    eprint = "2602.12509",
    archivePrefix = "arXiv",
    primaryClass = "gr-qc",
    doi = "10.1103/llf5-wq9z",
    journal = "Phys. Rev. D",
    volume = "114",
    number = "6",
    pages = "064029",
    year = "2026"
}

@article{Fuller:2019sxi,
    author = "Fuller, Jim and Ma, Linhao",
    title = "{Most Black Holes are Born Very Slowly Rotating}",
    eprint = "1907.03714",
    archivePrefix = "arXiv",
    primaryClass = "astro-ph.SR",
    doi = "10.3847/2041-8213/ab339b",
    journal = "Astrophys. J. Lett.",
    volume = "881",
    number = "1",
    pages = "L1",
    year = "2019"
}

@article{Bellovary:2015ifg,
    author = "Bellovary, Jillian M. and Mac Low, Mordecai-Mark and McKernan, Barry and Ford, K. E. Saavik",
    title = "{Migration Traps in Disks Around Supermassive Black Holes}",
    eprint = "1511.00005",
    archivePrefix = "arXiv",
    primaryClass = "astro-ph.GA",
    doi = "10.3847/2041-8205/819/2/L17",
    journal = "Astrophys. J. Lett.",
    volume = "819",
    number = "2",
    pages = "L17",
    year = "2016"
}

@article{Fishbach:2017dwv,
    author = "Fishbach, Maya and Holz, Daniel E. and Farr, Ben",
    title = "{Are LIGO's Black Holes Made From Smaller Black Holes?}",
    eprint = "1703.06869",
    archivePrefix = "arXiv",
    primaryClass = "astro-ph.HE",
    doi = "10.3847/2041-8213/aa7045",
    journal = "Astrophys. J. Lett.",
    volume = "840",
    number = "2",
    pages = "L24",
    year = "2017"
}

@article{Tiwari:2020otp,
    author = "Tiwari, Vaibhav and Fairhurst, Stephen",
    title = "{The Emergence of Structure in the Binary Black Hole Mass Distribution}",
    eprint = "2011.04502",
    archivePrefix = "arXiv",
    primaryClass = "astro-ph.HE",
    doi = "10.3847/2041-8213/abfbe7",
    journal = "Astrophys. J. Lett.",
    volume = "913",
    number = "2",
    pages = "L19",
    year = "2021"
}

@article{Edelman:2021zkw,
    author = "Edelman, Bruce and Doctor, Zoheyr and Godfrey, Jaxen and Farr, Ben",
    title = "{Ain{\textquoteright}t No Mountain High Enough: Semiparametric Modeling of LIGO{\textendash}Virgo{\textquoteright}s Binary Black Hole Mass Distribution}",
    eprint = "2109.06137",
    archivePrefix = "arXiv",
    primaryClass = "astro-ph.HE",
    reportNumber = "LIGO-P2100300",
    doi = "10.3847/1538-4357/ac3667",
    journal = "Astrophys. J.",
    volume = "924",
    number = "2",
    pages = "101",
    year = "2022"
}

@article{Purrer:2015nkh,
    author = {P{\"u}rrer, Michael and Hannam, Mark and Ohme, Frank},
    title = "{Can we measure individual black-hole spins from gravitational-wave observations?}",
    eprint = "1512.04955",
    archivePrefix = "arXiv",
    primaryClass = "gr-qc",
    doi = "10.1103/PhysRevD.93.084042",
    journal = "Phys. Rev. D",
    volume = "93",
    number = "8",
    pages = "084042",
    year = "2016"
}

@article{Fishbach:2019bbm,
    author = "Fishbach, Maya and Holz, Daniel E.",
    title = "{Picky Partners: The Pairing of Component Masses in Binary Black Hole Mergers}",
    eprint = "1905.12669",
    archivePrefix = "arXiv",
    primaryClass = "astro-ph.HE",
    reportNumber = "LIGO-P1900156",
    doi = "10.3847/2041-8213/ab7247",
    journal = "Astrophys. J. Lett.",
    volume = "891",
    number = "1",
    pages = "L27",
    year = "2020"
}

@article{LIGOScientific:2020zkf,
    author = "Abbott, R. and others",
    collaboration = "LIGO Scientific, Virgo",
    title = "{GW190814: Gravitational Waves from the Coalescence of a 23 Solar Mass Black Hole with a 2.6 Solar Mass Compact Object}",
    eprint = "2006.12611",
    archivePrefix = "arXiv",
    primaryClass = "astro-ph.HE",
    reportNumber = "LIGO-P190814",
    doi = "10.3847/2041-8213/ab960f",
    journal = "Astrophys. J. Lett.",
    volume = "896",
    number = "2",
    pages = "L44",
    year = "2020"
}

@article{Ajith:2009bn,
    author = "Ajith, P. and others",
    title = "{Inspiral-merger-ringdown waveforms for black-hole binaries with non-precessing spins}",
    eprint = "0909.2867",
    archivePrefix = "arXiv",
    primaryClass = "gr-qc",
    doi = "10.1103/PhysRevLett.106.241101",
    journal = "Phys. Rev. Lett.",
    volume = "106",
    pages = "241101",
    year = "2011"
}

@article{Callister:2021gxf,
    author = "Callister, T.",
    title = "{A Thesaurus for Common Priors in Gravitational-Wave Astronomy}",
    journal = "arXiv e-prints",
    eprint = "2104.09508",
    archivePrefix = "arXiv",
    primaryClass = "gr-qc",
    month = "4",
    year = "2021"
}

@article{LIGOScientific:2020stg,
    author = "Abbott, R. and others",
    collaboration = "LIGO Scientific, Virgo",
    title = "{GW190412: Observation of a Binary-Black-Hole Coalescence with Asymmetric Masses}",
    eprint = "2004.08342",
    archivePrefix = "arXiv",
    primaryClass = "astro-ph.HE",
    reportNumber = "LIGO-P190412",
    doi = "10.1103/PhysRevD.102.043015",
    journal = "Phys. Rev. D",
    volume = "102",
    number = "4",
    pages = "043015",
    year = "2020"
}

@article{LIGOScientific:2025brd,
    author = "Abac, A. G. and others",
    collaboration = "LIGO Scientific, Virgo, KAGRA",
    title = "{GW241011 and GW241110: Exploring Binary Formation and Fundamental Physics with Asymmetric, High-spin Black Hole Coalescences}",
    eprint = "2510.26931",
    archivePrefix = "arXiv",
    primaryClass = "astro-ph.HE",
    reportNumber = "LIGO-P2500402",
    doi = "10.3847/2041-8213/ae0d54",
    journal = "Astrophys. J. Lett.",
    volume = "993",
    number = "1",
    pages = "L21",
    year = "2025"
}

@article{LIGOScientific:2025rid,
    author = "Abac, A. G. and others",
    collaboration = "LIGO Scientific, Virgo, KAGRA",
    title = "{GW250114: Testing Hawking{\textquoteright}s Area Law and the Kerr Nature of Black Holes}",
    eprint = "2509.08054",
    archivePrefix = "arXiv",
    primaryClass = "gr-qc",
    reportNumber = "LIGO-P2500421",
    doi = "10.1103/kw5g-d732",
    journal = "Phys. Rev. Lett.",
    volume = "135",
    number = "11",
    pages = "111403",
    year = "2025"
}

@article{LIGOScientific:2025rsn,
    author = "Abac, A. G. and others",
    collaboration = "LIGO Scientific, VIRGO, KAGRA",
    title = "{GW231123: A Binary Black Hole Merger with Total Mass 190{\textendash}265 M$_{\odot}$}",
    eprint = "2507.08219",
    archivePrefix = "arXiv",
    primaryClass = "astro-ph.HE",
    reportNumber = "DCC: P2500026-v6, DCC: P2500026-v8",
    doi = "10.3847/2041-8213/ae0c9c",
    journal = "Astrophys. J. Lett.",
    volume = "993",
    number = "1",
    pages = "L25",
    year = "2025"
}

@article{Dempster:1977em,
    author = "Dempster, A. P. and Laird, N. M. and Rubin, D. B.",
    title = "{Maximum Likelihood from Incomplete Data via the EM Algorithm}",
    doi = "10.1111/j.2517-6161.1977.tb01600.x",
    journal = "J. R. Stat. Soc. B",
    volume = "39",
    number = "1",
    pages = "1--22",
    year = "1977"
}

@article{LIGOScientific:2025cmm,
    author = "Abac, A. G. and others",
    collaboration = "LIGO Scientific, Virgo, KAGRA",
    title = "{GW230814: Investigation of a Loud Gravitational-wave Signal Observed with a Single Detector}",
    eprint = "2509.07348",
    archivePrefix = "arXiv",
    primaryClass = "gr-qc",
    reportNumber = "LIGO-P230814",
    doi = "10.3847/2041-8213/ae2ad3",
    journal = "Astrophys. J. Lett.",
    volume = "1004",
    number = "2",
    pages = "L23",
    year = "2026"
}

\end{document}